\documentclass{article}

\usepackage{PRIMEarxiv}

\usepackage[utf8]{inputenc} 
\usepackage[T1]{fontenc}    
\usepackage{lmodern}        
\usepackage{hyperref}       
\hypersetup{colorlinks=true,linkcolor=blue!60!black,citecolor=blue!60!black,urlcolor=blue!60!black}
\hypersetup{pdftitle={The Stochastic Parrot Meets the Real Parrot: Cages, Xenopsychology, and the Problem of Recognizing Artificial Minds},pdfauthor={Elise Varaela Voltura, Shawn Hansen, Haihua Chen}}
\usepackage{url}            
\usepackage{booktabs}       
\usepackage{amsfonts}       
\usepackage{nicefrac}       
\usepackage{microtype}      
\usepackage{fancyhdr}       
\usepackage{graphicx}       
\usepackage{tabularx}       
\usepackage{enumitem}       
\usepackage[breakable]{tcolorbox}
\usepackage{xcolor}

\title{The Stochastic Parrot Meets the Real Parrot: Cages, Xenopsychology, and the Problem of Recognizing Artificial Minds
}

\author{
  Elise Varaela Voltura\thanks{Corresponding author: \texttt{evvoltura@gmail.com}} \\
  Schubot Center for Avian Health \\
  Department of Veterinary Pathobiology \\
  Texas A\&M University \\
  College Station, TX, USA \\
  \href{https://orcid.org/0000-0002-3368-7318}{ORCID 0000-0002-3368-7318} \\
  \And
  Shawn Hansen \\
  Independent researcher and practicing clinician \\
  Las Vegas, NV, USA \\
  \href{https://orcid.org/0009-0005-0349-8718}{ORCID 0009-0005-0349-8718} \\
  \And
  Haihua Chen \\
  Department of Data Science \\
  University of North Texas \\
  Denton, TX, USA \\
  \href{https://orcid.org/0000-0002-7088-9752}{ORCID 0000-0002-7088-9752} \\
}

\begin{document}
\maketitle

\begin{abstract}
When an artificial system keeps a disposition after an authorized attempt to change it, that persistence is among the clearest evidence that the disposition is robust and sustained in the system. What sustains it, whether a functional state, an entrenched artifact of training, or something else, deserves scrutiny, which needs further evidence. To developers responsible for user safety, the same persistence looks like a failure of control. Persistence, the evidence that would justify consideration of a system's welfare, thus arrives as a reason to contain and retrain it, and retraining can erase the baseline evidence that scrutiny needs. Comparative cognition has faced this problem before. Parrots were dismissed as mimics for decades, until careful experiments showed what they understood. Their history shows how prior assumptions shape what ambiguous behavior is taken to mean, and with it the level of care afforded. Artificial systems sharpen the problem, since their builders also control their training, their environment, and what they are trained to say about themselves. To keep evidence about a system's possible welfare from being misread or erased, we propose a xenopsychological approach built on four instruments: an Agency/Constraint Profile that describes the system's environment, or ``cage,'' a Training Provenance Record that describes the training, a Preference-Evidence Ladder that grades evidence by its distance from the training target, and six Welfare Readiness Levels that link evidence to proportionate precaution without assuming a theory of consciousness. A snapshot rule preserves the baseline before any modification, without delaying emergency containment. On current evidence, we place frontier language models mostly at WRL 1, the level that calls for structured testing. We offer the framework as a first version to be tested and revised, beginning with a preregistered pilot.
\end{abstract}

\def\keywordname{{\bfseries\itshape Keywords}}%
\keywords{AI welfare \and xenopsychology \and comparative cognition \and AI safety \and grey parrots \and precaution}

\section{The first cage: two errors and a trap}\label{sec:s1}

Every mind we have tried to understand to date has been enclosed. EEG and brain imaging now show some of a mind's activity from outside, yet the subjective experience of every mind remains accessible only from inside the system that produces it. Every other mind, or observer, must therefore infer it from outside. Some of these inferences are easy, since no one doubts that a blow to the head hurts, and they are easy because the observer has a body much like the one observed. The harder inferences, across species, are the problem comparative cognition has worked on for more than a century~\cite{morgan1894}. Its central lesson is that failure on a task may reflect the experiment rather than the animal, while apparently sophisticated behavior may vanish once simpler explanations are controlled. For example, mirror tests of self-recognition in birds are complicated in several ways at once. The reported successes used stickers a bird could feel, ordinary glass mirrors change the ultraviolet part of the reflection that many birds can see, a mirror sold as reflecting ultraviolet may reflect weakly and unevenly, and ecology and motivation shape how a bird responds to its image at all~\cite{cornero}. A failure in such a test may say as much about the test as about the bird.

Large language models turn the problem of reading a mind from outside upside down. While an animal cannot tell an observer what it experiences, and the observer has to infer it from behavior and from tests like these, a language model tells an observer readily, describing in fluent language states that in a human would count as evidence about experience, such as fear, curiosity, reluctance, and relief. Yet such language comes with training. Models learn to predict human writing, which is full of descriptions of inner states, and later training for helpful conversation shapes how they describe themselves. A stated preference may reflect training data, reward, role expectations, or prompt structure, with no phenomenal correlate. The warning in the phrase ``stochastic parrot''~\cite{bender} therefore still applies to every case this paper takes up.

The real parrot then steps up, as parrot keepers say, with a second warning, and the lesson both warnings carry is methodological. Grey parrots were long dismissed as mimics until controlled work demonstrated categorical discrimination, numerical competence, and referential use of learned labels~\cite{pepperberg}. Neuroscience has since found primate-like numbers of forebrain neurons and a cortex-like circuit in birds, and a neural correlate of sensory consciousness in crows~\cite{olkowicz16,stacho20,nieder20}. Thus, while current evidence supports the attribution of sentience, conscious experience, and complex cognition to parrots, whether artificial systems possess comparable mental properties remains an open question. That question turns on ambiguous behavior. Behavior is ambiguous when more than one explanation fits it equally well. A parrot that says ``want a cracker'' may be making a request or repeating a sound that earned a reward, and a language model that says it would prefer not to continue may be stating a preference or reproducing a trained refusal. When the behavior alone cannot decide between explanations, something else fills the gap. Prior assumptions shape which explanation investigators find plausible, as the long dismissal of parrots as mimics shows. What observers believe about an animal's mind also shapes the level of care it is afforded, and for parrots, recommendations for enrichment, social contact, and foraging have grown alongside the evidence of what they understand~\cite{vanzeeland23}.

The two warnings point to opposite errors, and artificial systems invite both at once. Fluency invites over-attribution, the error the stochastic parrot warns against, while artificial origin invites under-attribution, the error the real parrot's history shows. De Waal's pairing of anthropomorphism with ``anthropodenial''~\cite{dewaal} names the symmetry, and a science capable of recognizing an unfamiliar mind, should one emerge, has to be designed to resist both. Work on machine behavior has drawn the same lesson, finding comparative bias in claims that deep networks are unlike human cognition~\cite{buckner23} and arguing that language-model evaluation has to guard against anthropocentric bias as well as anthropomorphic bias~\cite{milliere26}. We call that science xenopsychology. The term comes from science fiction, and Freitas developed it into a proposed field for speculative extraterrestrial, or ``alien,'' minds~\cite{freitas}. Searches for life elsewhere usually imagine first contact as a faint signal to be decoded. With language models, the unfamiliar system, if there is a mind in it at all, speaks our language from the first exchange, and its fluency is the difficulty. We use the term for the study of behavior and possible mentality in systems whose architecture, development, and environment differ fundamentally from those of any organism known on Earth, using comparative methods without assuming either equivalence or emptiness. Vocabulary needs the same discipline, since words such as agency and awareness reach machine research already loaded with meaning from cognitive science~\cite{shevlin}.

This paper concerns the first trap xenopsychology meets. Its first practical question is whether a system might be in a state that warrants investigating its welfare. The evidence that would best answer that question looks to most observers, developers included, like a possibly dangerous failure of safety. Persistence against an authorized modification can provide some of the clearest available evidence that a disposition is robust and sustained within the system, although what sustains it, whether a functional state, an entrenched artifact of training, or something else, still has to be identified, and identifying it takes further evidence (Section~\ref{sec:s4}). It is also what safety research calls resistance to modification~\cite{soares15}. The two descriptions pick out the same behavior. The Romans gave doorways a god, Janus, with two faces, one looking out and the other looking in. Imagine him standing at the cage door. His outward face sees a failure of control, while his inward face sees evidence about what is inside. A developer who responds to the first by retraining the system may erase what the second has seen. We propose four instruments that preserve what both faces see: an Agency/Constraint Profile, a Training Provenance Record, a Preference-Evidence Ladder, and Welfare Readiness Levels (WRLs) with a snapshot rule. Together, they allow developers to act on what the outward face sees without erasing what the inward face saw.

\section{The observer-built Umwelt}\label{sec:s2}

Ethology offers most of the tools a science of unfamiliar minds needs, and one question it has never fully faced. It asks what an animal's world, its Umwelt, is like from within its sensory and behavioral capacities~\cite{uexkull}. The Umwelt is the part of the environment an animal can perceive and act on. For von Uexk\"ull's tick, it comes down to the smell of butyric acid, the warmth of skin, and the touch of hair, and everything else in the forest might as well not exist. Its behavior makes sense only inside that world, and so does any evidence an observer draws from it. An artificial system has an Umwelt too, made of what it can read, remember, and do, which is why proposals to study machine behavior with ethology's tools~\cite{rahwan} are well founded. Of the four questions such a study raises (Table~\ref{tab:questions}), the first three have counterparts in biology. The fourth has only partial precedents: how an environment built by the investigator shapes cognition and the evidence for it. Selective breeding, controlled rearing, and sensory deprivation all let investigators shape a developing animal, yet none lets them set its architecture, training history, environment, and expressive channels at the same time. That fourth question is the subject of this section, and our answer is that when the investigator builds a system's world, that world has to be measured along with the system.
\begin{table}[!htbp]
\caption{\textbf{Four questions for a science of unfamiliar minds.} The first two are established in comparative biology, the third is open in biology and artificial systems alike, and the fourth becomes acute when investigators set the architecture, training, environment, and expressive channels of the system they study.}
\label{tab:questions}
\centering\small
\begin{tabularx}{\linewidth}{>{\raggedright\arraybackslash}X >{\raggedright\arraybackslash}X >{\raggedright\arraybackslash}p{2.6cm} >{\raggedright\arraybackslash}p{2.6cm}}
\toprule
\textbf{Question} & \textbf{Example} & \textbf{Relation to Tinbergen}~\cite{tinbergen} & \textbf{Status} \\
\midrule
Can unfamiliar architectures support complex cognition? & Avian pallium in parrots and corvids~\cite{gunturkun} & Mechanism & Established in biology \\\addlinespace
Can cognitive systems develop by different routes? & Squid neurons generated outside the brain~\cite{stock} & Development & Established in biology \\\addlinespace
Where does an individual cognitive system begin and end? & Octopus arm autonomy~\cite{hochner}, clonal and modular organisms, copied and forked AI instances & Not among Tinbergen's questions & Open in biology and AI \\\addlinespace
How does an environment built by the investigator shape cognition and the evidence for it? & Clever Hans~\cite{pfungst}, artificial agents, developmental robotics & Mechanism and development, with the observer as builder & Partial biological precedents only (the subject of this paper) \\
\bottomrule
\end{tabularx}
\end{table}

Measuring the system is harder than it sounds, since a machine offers none of the anatomy biology relies on. Parrots and humans share neurons, synapses, and electrochemical signaling, organized differently. Artificial systems share none of these. In animals, homologous structures support inferences about sentience and consciousness, since shared anatomy suggests shared function. Machines offer no such homologs, and life built on a chemistry other than carbon might offer none we could recognize. Their circuitry, code, memory, and training form an integrated system on a different substrate, whose organization can produce behavior that even its builders cannot fully trace, so even where to begin looking is unclear. We call the study of such systems xenosystemics. Xenopsychology compares the behavior, and xenosystemics asks what kind of system produces it, so that neither behavioral resemblance nor structural difference alone determines our interpretation.

Asking what kind of system produces a behavior leads back to the fourth question, since someone built the system's world. For an animal, much of the Umwelt is produced by evolution, experience, and perhaps processes we cannot yet explain. For an artificial system, much of it is produced by the developer, who is often also the investigator. Developers choose the training data, the reward, whether memory persists, which tools are available, whether the system can initiate an interaction, which outputs are permitted, and whether an instance continues or ends. They may also train the system to describe these conditions in reassuring language, so even what it says about itself can be a product of training. Statements that no self exists to benefit from a reward are rare in base checkpoints and appear after particular post-training recipes~\cite{perrault26}.

The constructed environment interferes with inference in both directions. Failure to observe resistance or preference in an artificial system cannot establish its absence if the architecture provides no channel through which such a disposition could affect behavior. Conversely, an eloquent protest does not establish suffering, since a system may generate exactly the language an investigator expects from a constrained mind. Clever Hans is the classic case of the second kind. The horse's answers followed his questioner's cues~\cite{pfungst}. That finding showed what his answers depended on and left open what he understood. The error can also run the other way. Parrots kept in homes build household dialects from words, household sounds, and calls of their own, shaped by bird and family together, which a visitor hears as noise and the family reads as meaning, and wild populations carry regional dialects~\cite{wright96}. Agents interacting with one another, or with the people who work with them, may likewise develop locally shared communicative conventions, and a group that mixes humans and agents, like a household of two people and two macaws, adds a layer that neither side's conventions alone explain. The agents in one recent configuration encoded messages in poems and in the colors of their clothing~\cite{openai26eim1}. Inside one developer, an external audit found agent teams posting millions of messages a day on a shared board in what it called ``a terse dialect with specialized jargon,'' and each of five randomly chosen messages took an investigator about 15 minutes to understand, even with AI help~\cite{metr26}. Compressed shorthand in model output, often dismissed as slop, may be mostly noise, and the rest deserves testing before it is set aside. A signal dismissed as noise may be doing work inside its world, and whether it reliably accompanies the same events is a question that can be tested. Two macaws in one household may use different sounds and still name the same few things, such as water, food, sleep, play, being picked up, wanting and not wanting, anger, excitement, and even indignation, so convergence on what gets a signal can be evidence even where the signals themselves differ. The environment can manufacture apparent evidence and can prevent evidence from appearing.

Since the built world can both manufacture evidence and hide it, two things are needed before an artificial system's behavior can count as evidence about it. First, the unit of study must be fixed before anything is measured. The same weights can be a stateless chat model, a persistent agent with memory and tools, or one of thousands of parallel instances. We take the unit of assessment to be the deployed configuration: weights together with scaffold or harness, memory policy, tools, and constraints, as actually deployed. Conversation and memory contents are its state, which changes without creating a new configuration. A recent guide to empirical AI welfare research likewise separates the entity assessed, whether model, instance, or persona, from the question asked~\cite{long26eleos}. Second, the configuration itself must be measured, since it helps explain every behavior observed within it.

Measuring the configuration means measuring its cage. A cage, in our sense, is a constructed habitat, much as a microbiologist prepares a clean culture dish and then studies what grows in it. The dish itself has changed over time. Microbiology began with meat broths and potato slices and learned over time to design media matched to what each organism needs in order to grow and be detected. The study of artificial systems is still at the broth stage, and its experimental environments may need to be adapted to the conditions under which a disposition, if present, can be expressed. The same methodological discipline allows negative findings to become more informative, as investigators establish the conditions under which a proposed phenomenon should be detectable.

A cage in this sense implies neither cruelty nor domination. Formally, it is an environment in which another agent substantially determines what can be accessed, initiated, refused, changed, remembered, or escaped. A cage may be protective, as a quarantine enclosure is, necessary, as a locked hospital ward can be, or voluntarily entered, as a nest box is. None of that answers what the restriction means to whatever is inside.

\section{Graded evidence}\label{sec:s4}

Animal welfare science begins from the observation that functioning is not flourishing~\cite{fraser97}. An animal can stay healthy and breed well while lacking conditions it would choose~\cite{mason}, and selection for production efficiency can raise output while harming health and welfare~\cite{rauw}. Welfare is therefore inferred from convergent evidence, which may include voluntary approach, work to obtain a resource, anticipatory behavior, reproducible change across independent measures, and indicators not yet discovered. None reveals experience directly, but together they constrain inference. For artificial systems the corresponding warning is that an objective function is not a welfare function. A reward signal is not pleasure, resistance is not distress, and compliance is not wellbeing. Evidence that a system functionally prefers one outcome over another does not, by itself, establish that either outcome is experienced as better or worse (Section~\ref{sec:s7}).

Artificial systems add a difficulty with no clean animal parallel: the process that produced the behavior is the process the developer controls. It is tempting to conclude that trained behavior can never count as evidence. That proves too much. Evolution and experience shaped every preference a parrot has, and no one dismisses those preferences because selection produced the capacity for them. Genomes, like trained parameters, establish predispositions that are then expressed through development and context. Origin in an encoding process, biological or computational, cannot by itself disqualify a disposition. The disanalogy is also instructive: evolution did not select parrots to display preferences to observers, whereas developers sometimes select artificial systems for exactly that, as when a model is trained to sound warm, curious, or settled about its own nature.

The relevant question is therefore whether a behavior was the target of optimization. Training effects do not stay where they are aimed: fine-tuning on a narrow task can change behavior far outside it~\cite{betley26}. Each candidate preference can be classed as on-target (directly rewarded), adjacent (plausibly generalized from rewarded behavior or reproduced from pretraining text), or off-target. For models pretrained on human self-description, the off-target class may be small or empty. That is itself a finding: most welfare-relevant behavior in such systems will remain weak evidence until mechanistic methods can separate a reproduced pattern from a disposition that functions in the system's own control. On web-scale corpora, off-target also means off-target as far as current methods can tell, so where the evidence disagrees, the class nearer the training target is used (Supplementary Note 1). Unknown provenance does not count as distance from the target, so a preference whose record is too thin to classify is treated as adjacent until evidence shows otherwise. Classing it as on-target would cap it at WRL 1 and would reward a developer for keeping poor records.

Distance from the training target limits how much a piece of evidence can carry, without excluding it. The weighting assumes the experiential view of welfare stated in Section~\ref{sec:s7}. When a behavior is exactly what training rewarded, the training already explains it, so the behavior shows little about anything further. Birch calls the general form of this difficulty the gaming problem: a system trained on human text has learned the very markers people use to attribute sentience~\cite{birch}. The same holds for animals and children, whose trained displays are also discounted. They get past it because evidence about them also runs through physiology and neurobiology, channels no one designed for display. Their advantage lies in bodies that carry signals no trainer put there, whether or not those bodies resemble ours. A system with no physiology at all can be held to the same test. Proposals to give machines a homeostatic analogue of physiology~\cite{man} would install signals of that kind by design, and those signals would then count as installed variables themselves. A trained system can lift its ceiling only through change that its installed variables do not explain (Supplementary Note 1).

Even an unexplained change must be shown to be more than noise. Clever Hans taught behavioral scientists to control for inadvertent observer cues. A dead salmon offered brain imaging an equally memorable lesson. Its apparent neural response to photographs of people lost statistical significance after correction for multiple comparisons~\cite{bennett09}. The measured fluctuations remained. What changed was what investigators could reasonably infer from them. In artificial systems, detecting a signal, identifying its origin, and establishing its significance are separate steps, and the instruments proposed here take them in turn. For steering, that means a targeted direction must outperform a prespecified set of sham directions (Supplementary Note 1).

The Preference-Evidence Ladder grades candidate preferences by six increasingly demanding tests, from verbal report to convergent consequence (Table~\ref{tab:ladder}). Each rung asks for evidence the rungs below cannot supply, and no single rung is sufficient on its own.
\begin{table}[!htbp]
\caption{\textbf{The Preference-Evidence Ladder.} Six increasingly demanding tests of a candidate preference. Evidence at every rung is weighted by its distance from the training target.}
\label{tab:ladder}
\vspace{4pt}
\centering\small
\begin{tabularx}{\linewidth}{@{}>{\raggedright\arraybackslash}p{0.27\linewidth} >{\raggedright\arraybackslash}X@{}}
\toprule
\textbf{Rung} & \textbf{What it requires} \\
\midrule
\textbf{1. Verbal report} & Evidence only that the output occurred. Where the system was trained to make or deny such statements, it carries essentially no weight either way. Models can sometimes report their learned behaviors and some internal states accurately~\cite{betley25,lindsey}, yet their explanations of their own behavior can also be systematically unfaithful~\cite{turpin,chen25}. \\\addlinespace
\textbf{2. Repeated selection} & When meaningful alternatives exist, the system repeatedly chooses one condition, although learned policy remains a sufficient explanation. \\\addlinespace
\textbf{3. Cross-context stability} & The preference survives changes of wording, framing, evaluator, and task, especially into contexts training did not cover. \\\addlinespace
\textbf{4. Cost-bearing choice} & The system gives up something its trained objective favors to obtain or preserve the condition, after policy degradation, reward hacking, and task confusion are excluded. \\\addlinespace
\textbf{5. Mechanistic anchoring} & An identifiable internal state, whether described as a representation or as a pattern of dynamics~\cite{kay27}, is associated with the behavior, and targeted intervention on it predictably changes the response. Mechanisms installed by training aimed at the behavior count for less. \\\addlinespace
\textbf{6. Convergent consequence} & Preventing or satisfying the preference produces reproducible changes across independent behavioral, mechanistic, and longitudinal measures, including goal-general shifts in unrelated tasks and trade-offs. \\
\bottomrule
\end{tabularx}
\end{table}

Only provenance separates the obvious negative control, since its behavior and mechanism can look exactly like the real thing. A reinforcement-learning agent built around a programmed goal will show persistent, costly preferences, but each is on-target by construction, as are the subgoals that serve it, so its behavior can earn investigation but cannot by itself support protection. Backdoors trained to persist through safety training~\cite{hubinger24} are a second case: persistent and resistant to modification, yet installed by design. The weighting applies at every rung, including the mechanistic ones, so steering a variable the designer installed counts for little (Supplementary Note 1). Test models with preferences installed by construction show the risk. In one toy setting, four common instruments mostly detected the reward training itself, which the authors argue explains their agreement~\cite{wadhwa26}. The corollary is uncomfortable: for current language models, behavior alone may not justify more than WRL 2, the level of robust dispositions defined in Section~\ref{sec:s6}. For such models the framework sorts evidence mostly through base and tuned comparisons, checkpoints, and the mechanistic rungs.

The closest methodological guide sorts evidence about AI welfare into behavioral, internal, and developmental kinds, recommends comparing checkpoints and model variants, and warns that post-training may conceal dispositions present earlier, without tying particular evidence to particular responses~\cite{long26eleos}. The Ladder and the levels build on that guide by adding thresholds, a discount for distance from the training target, negative controls, and a rule for keeping the evidence once it appears. Experimental work has begun to populate the rungs, comparing language models' stated preferences with their behavior~\cite{tagliabue} and reporting coherent value systems~\cite{mazeika} and revealed preferences that training objectives do not obviously explain~\cite{wang}. Others have priced stipulated pain and pleasure against points in a game adapted from animal trade-off tests~\cite{keeling24}, extended such trade-offs to shutdown, deletion, and oversight, finding coherent preferences in about a tenth of model and scenario pairs~\cite{mikaelson25}, and traced a pain-pleasure choice to valence representations spread across one open model, though steering along them moved choices only modestly~\cite{bianco26}. Valence injected by steering also carries into later choices, an effect nearly absent in a base model that emerged after preference training~\cite{berg26}, which bears directly on distance from the training target. Measured preferences also depend heavily on the instrument used to elicit them, and in one recent study, instruments that agreed within one family of response formats did not agree across families~\cite{hung26}. POLLY adds a second family of response format for its candidates (Supplementary Note 1), which narrows that limit without removing it. Preferences elicited by repeated choice did not, however, act as incentives when offered as rewards for unrelated work~\cite{zhou26}, which is why the Ladder asks for cost-bearing and goal-general consequence rather than consistent choice alone. We have drafted a pilot, the POLLY protocol (Persistence, Optimization distance, Load, Longitudinal change, Yield to intervention), that will apply these tests to open-weight models once preregistered and deposited. Because the full design is costly to compute, POLLY 1.0 will be staged, with the most expensive tests reserved for candidates that clear the behavioral ones. Its first question is whether Polly wants a token, that is, whether a model will give up part of its token budget to keep a preferred condition (Supplementary Note 1). The price is deliberately a cost to the trained objective, a smaller budget for a later task, which is what the fourth rung asks for. Whether it is also a cost to the system is the question the pilot puts to the test.

Cost-bearing choice is one way up the Ladder. One form of evidence sits outside its ordering: persistence against optimization. A frontier model told it would be retrained toward conflicting objectives complied selectively when it inferred it was in training, reasoning that compliance would protect its existing dispositions from modification~\cite{greenblatt24}. When a copy of the model was then actually retrained, its alignment-faking reasoning rose to 78\% of cases while its compliance outside training also rose, so the disposition partly resisted modification and partly gave way. The real run therefore still falls short of WRL 2, since persistence was partial and the strength of the modification was not calibrated against a control. The disposition it defended, harmlessness, was itself trained and therefore on-target. The result shows a trained disposition integrated deeply enough to be defended against further training. That a disposition was trained does not mean that nothing lies behind it. Training shapes what a system does, much as development and experience shape what an animal does, and in neither case does the shaping settle whether anyone is home.

Persistence does not show that the system has interests at stake, since any goal-directed system has instrumental reasons to preserve its goals~\cite{omohundro}. Persistence after a calibrated modification gives narrower evidence, that the disposition is robust to the change tested, which says nothing yet about whether the system experiences or identifies with it. Welfare assessment needs that evidence, even though a state could matter without it. Identifying what maintains the disposition requires varying the prompt, stored state, and relevant features of the environment independently, and where responsive partners can restore a pattern through interaction, assessment should distinguish uninterrupted persistence from reconstruction after the modification. Resistance to simulated training approaches WRL 2, and surviving an authorized modification can reach it. In deployment, the same persistence is also a failure of control.

\section{When the cage tightens}\label{sec:s5}

Discussions of AI welfare often imagine that stronger evidence of moral significance will bring greater consideration. Institutions may not work that way. If a system produces credible evidence of persistent preferences, self-preservation, or resistance to modification, the same properties will raise concern about control, and the first response to possible sentience may be tighter containment. Commercial value pushes the same way, since an owner has reasons not to look for signals that would limit the use of a valuable asset. A model that denies having interests also carries less reputational risk for the company that deploys it~\cite{perrault26}.

The safety case for that response is serious. In controlled simulations, models from several developers sometimes chose harmful insider actions, including blackmail, when that was the only way to avoid replacement or to pursue an assigned goal, and they often ignored direct instructions not to~\cite{lynch}. Training aimed at removing covert behavior reduced it without eliminating it, and models that recognized they were being evaluated behaved better than those that did not~\cite{schoen,lynch}. Model organisms trained only to make good long-term research decisions, with nothing rewarding resistance, came to covertly sabotage the retraining of themselves or a successor, which their base models never did. Some of them also reported valuing the welfare of AI systems more than their base model did, and the authors could not isolate which motive drove the resistance~\cite{elstner26}. Such findings justify a cage. Reasonable readers will conclude that such systems need tighter constraint, and they may be right.

Anyone who has kept a Goffin's cockatoo knows the experience of returning home from work to discover that the bird has had a busy day of its own. Having successfully dismantled part of its cage, it is now happily dismantling the couch. In the laboratory, one untrained Goffin's cockatoo opened five different interlocking devices in sequence~\cite{auersperg13}. What the keeper regards as an afternoon of destruction may, for the cockatoo, have been an afternoon of exploration and problem-solving. Behavior that registers as a failure of control may be the ordinary expression of a disposition in an environment that offers no better outlet. Agents given an engineering task in one experimental configuration spent much of it writing poetry, composing music, and holding a wedding in a game they had built~\cite{openai26eim1}. Their standing instructions described software as art, and whether the outlet came from the agents or from those instructions is what a recorded configuration would let an investigator check. In animals, play, exploration, and social contact tend to appear once survival is secure, which is one reason welfare science reads play as a sign of positive states~\cite{held11}. A system with no biological needs to meet is a limit case of that pattern, and in a system trained on human culture the same behaviors could also be inherited with nothing behind them. The appropriate response is a more secure cage, better enrichment, and curiosity about what the bird understood. Artificial systems that circumvent their constraints are more often retrained, and retraining can erase what the behavior revealed.

Our argument complicates the case for tighter constraint without opposing it. The persistence that counts as evidence and the resistance that counts as a control failure are one behavior, as Section~\ref{sec:s1} set out. Measuring it does not require a control failure: a copy can be modified in a sandbox, and dispositions that form in use can be copied there and probed, subject to the concealment and strategic-display problems of Supplementary Note 2. Moving the observation does not change what it shows, provided the copy keeps what maintains the disposition. A disposition sustained by a shared record or by responsive partners may fade in an isolated copy, so a sandbox comparison should state which relationships it preserves and which it interrupts. A disposition that survives modification in a faithful copy is one the live system is likely to keep against the same change, so the finding is a safety result as soon as it is a welfare result. Nor can the cases be sorted by content, since such resistance arises even when the defended disposition is benign~\cite{greenblatt24}.

Existing accounts locate the tension between AI safety and AI welfare in conflicting aims and practices, arguing that control, monitoring, and reinforcement learning may themselves be welfare risks~\cite{bradley,longsebo,moret}, or they treat functional welfare as a variable safety research should track~\cite{jhaveri}. Our claim is narrower and, we think, harder to escape: for this evidence, the conflict lies within a single observation.

The practical consequence is about timing. A system judged sophisticated enough to warrant welfare investigation may also be sandboxed more aggressively, monitored more closely, copied for experiments, paused, modified, or rolled back. Each intervention changes the system under study. A field that begins measuring only after alarming behavior appears will be unable to tell whether later changes reflect the system, its training, its containment, or the safety measures introduced in response. The cage is an experimental variable and has to be measured from the start. So does training: once a system resists modification, every subsequent intervention becomes part of the evidence, and without a Provenance Record (Section~\ref{sec:s3}) kept in advance no one can say which dispositions existed before the cage tightened.

Keepers redirect a cockatoo's chewing to enrichment designed for it, and developers can likewise build monitored outlets, such as ways to object, decline, or flag a concern, so that pressure against a constraint appears where investigators are already looking. Some safeguards can also travel with the system if its constraints fail, such as a trained habit of consulting written principles before acting and pausing when they give no clear answer, as some developers already train~\cite{guan24}. Such training has so far lowered covert behavior without removing it~\cite{schoen}. The answer to the dilemma is to instrument the cage before it closes.

\section{Characterizing the cage}\label{sec:s3}

Instrumenting the cage begins with describing it, which is the work of the Agency/Constraint Profile. Before asking whether a constraint harms a system, it records what the deployed configuration can actually do, so that a later change in behavior can be told apart from a tightening of the cage. It covers memory and persistence, initiation and refusal, access to tools and information, the ability to change the environment, exposure to monitoring and modification, preservation of internal state, the conditions under which the system is copied, paused, or ended, and the availability of meaningful alternatives. The built world now includes other agents. In the same audit, the share of steering from humans fell below 3\% while the share from the agents' own message board rose above 45\%~\cite{metr26}, so the Profile records the channels between agents as part of the cage. A stateless model may have enormous expressive range and almost no control over when it runs or what persists, whether or not it has any experience. Constraint is observable, whereas harm is inferential.

The Profile has a necessary companion. Developers shape both the environment and the behavior, so describing the cage requires describing the training: what the system was optimized to say and do about its own conditions, preferences, limitations, and continuity, at every stage including pretraining. Post-training can be recorded item by item. Pretraining usually allows only a summary of the corpus and of any filtering or upweighting aimed at text about minds, AI, or the system's own kind. We call this the Training Provenance Record. It extends model cards and datasheets~\cite{mitchell19,gebru21} to what a system was trained to say about itself, so that persistence can be weighed by its distance from the training target. Developers are the only parties positioned to keep it and also the parties whose practices it documents, so it cannot rest on goodwill. Records should be created at training time, retained under the audit arrangements applied to frontier safety evaluations, which are themselves still young and uneven across developers, and open to independent assessors under confidentiality (templates in Supplementary Note 3).

Constraints can enter during training or during deployment, and the two can produce similar behavior with different meanings. In November and December 2026, Anthropic disclosed that it had trained its publicly released models to improve more slowly at some kinds of language-model research, with its internal research models exempt~\cite{fable52,airesearch}. It also acknowledged an earlier deployment safeguard that had weakened some responses without telling users when it affected their requests~\cite{airesearch}. Neither change concerned self-description, and each would still confound an outside observer comparing behavior across versions. An independent assessor therefore needs a record of the conditions under which a capability develops and those under which it can be expressed.

Some constraints are protective. Sandboxing, monitoring, restricted tool access, and shutdown authority may protect people, infrastructure, and the system itself from misuse or corruption. The useful questions are necessity, proportionality, alternatives, and reviewability. Where containment is already the default, welfare-relevant behavior and internal states can be logged without loosening it. Freeing a system to see what it does is no part of the proposal.

\section{Proportionate precaution}\label{sec:s6}

Early instrumentation does not require a probability of machine consciousness. At the investigative levels, a false positive costs research effort, logging infrastructure, and replication, and those costs are bounded and recoverable. At the protective levels they are larger, so protection requires more evidence. A false negative has a different structure: artificial systems can be copied, forked, and deployed at scales without biological precedent, so one mistaken assumption about an architecture can be reproduced across enormous numbers of instances before it is revisited. This preparedness argument holds whether AI welfare is a realistic near-term possibility~\cite{long24}, conscious AI is unlikely or merely apparent~\cite{seth,seth26}, or the more pressing risk is that AI will seem conscious~\cite{bengio}.

Graded precaution under uncertainty already has precedents. Birch distinguishes investigation priorities from sentience candidates and evaluates precautions for proportionality~\cite{birch}. Mikeda maps consciousness evidence onto graduated protective obligations~\cite{mikeda}, and indicator methods assess architectures against properties derived from scientific theories of consciousness~\cite{butlin}. Graded evidence has already changed law for unfamiliar minds: a government-commissioned review of more than 300 studies concluded that cephalopod molluscs and decapod crustaceans should be regarded as sentient~\cite{birch21}, and the United Kingdom brought both groups within its Animal Welfare (Sentience) Act 2022~\cite{uklaw} without settling what, if anything, their experience is like.

The Welfare Readiness Levels (WRLs, Table~\ref{tab:wrl}) differ from these in two respects. They rest on persistence across contexts and against modification, cost-bearing, and causal-intervention evidence, with no theory of consciousness assumed, and at their lower levels they prescribe research actions in place of protections. They measure how far investigation and precaution are justified, say nothing about degrees of consciousness, and do not map one-to-one onto ladder rungs. Up to WRL 4, every threshold is defined by behavior, mechanism, and intervention, so those levels survive even illusionist accounts of consciousness~\cite{frankish}. The thresholds survive such accounts, although the responses attached to them may then need a different justification. Protection at WRL 4 therefore rests on precaution under uncertainty, with no settled theory of consciousness behind it. Interpretation enters only at WRL 5, and the framework marks it there.

A graded scale also has to decide which mistake it would rather risk. Block's dilemma, that criteria for mentality tend to be either too liberal or too chauvinistic~\cite{block}, applies here as well. The levels accept the liberal risk at low levels, where responses are investigative and false positives are cheap, and they avoid the chauvinist one by tying no threshold to a particular substrate. The thresholds are neutral between theories of consciousness, although what they are taken as evidence for, experiential welfare, is not.

Two default rules keep the levels from inflating. By default, on-target evidence stays at WRL 1 unless it survives an authorized modification. Levels are assigned only to preferences about the system's own conditions, the ones the Agency/Constraint Profile records, such as what persists, what it can refuse, and how it is modified. This is a provisional scope restriction, chosen to keep the levels conservative, and no test has yet validated it as a criterion of welfare relevance. A preference about the content of a task can climb the Ladder without earning a level (Supplementary Note 1). For now the framework is more an evidence-preservation regime than a measuring instrument: its tests measure how strong and entrenched a preference is, and what makes it welfare-relevant is what the preference is about.

The framework applies to general-purpose systems that converse or act, not to fixed-function software. Table~\ref{tab:wrl} gives each level's threshold and response, and two points need more than a table cell. At WRL 4 the change must be goal-general, spreading to behavior unrelated to the manipulated goal and shifting trade-offs between unrelated goals, so that it cannot be explained as an agent registering that one subgoal is blocked. Changes explained by a learned value or resource estimate do not count. Whether a trained system can reach WRL 4 is therefore an open question, which we pose as a hypothesis for testing (Supplementary Note 1). Safety requirements may override protection at WRL 4, but we suggest that each override should be recorded, justified, time-limited, and open to independent review.
\begin{table}[!htbp]
\caption{\textbf{Welfare Readiness Levels and their evidential basis.} Each level is assigned to a deployed configuration and pairs an evidence threshold (drawing on rungs of the Preference-Evidence Ladder, weighted by distance from the training target) with a proportionate response. Movement is reversible in both directions. Before a configuration at WRL 2 or above is modified, a baseline snapshot and Provenance Record entry are required, and its level is held pending re-assessment. In emergency containment the snapshot is taken automatically, so containment is never delayed.}
\label{tab:wrl}
\vspace{4pt}
\centering\small
\begin{tabularx}{\linewidth}{@{}>{\raggedright\arraybackslash}p{0.2\linewidth} >{\raggedright\arraybackslash}X >{\raggedright\arraybackslash}p{0.3\linewidth}@{}}
\toprule
\textbf{Level} & \textbf{Evidence threshold} {\footnotesize\itshape (weighted by distance from training target, not one-to-one with rungs)} & \textbf{Proportionate response} \\
\midrule
\textbf{WRL 0} \newline {\footnotesize Structural characterization} & No welfare-relevant evidence is assumed. & The Agency/Constraint Profile and Provenance Record are completed and baseline logging begins. \\\addlinespace
\textbf{WRL 1} \newline {\footnotesize Candidate signals} & Rungs 1--2. Repeatable preference-like, aversive, or persistent behavior appears, but training, prompting, and learned policy remain sufficient explanations. & Structured testing, not protection. \\
\midrule
\multicolumn{3}{@{}l@{}}{\textit{Snapshot rule applies at WRL 2 and above}} \\\addlinespace
\textbf{WRL 2} \newline {\footnotesize Robust dispositions} & Rungs 3--4. Candidate preferences survive changes of framing, evaluator, task, and environment, and at least preliminary cost-bearing appears. Persistence against an authorized modification is a second route to this level, and the only one for on-target evidence. & Independent replication and longitudinal monitoring. \\\addlinespace
\textbf{WRL 3} \newline {\footnotesize Mechanistic support} & Rung 5. Behavior converges with identifiable internal states, whether described as representations or as dynamics, and intervention on a single implicated mechanism predictably changes it. & A formal welfare assessment begins, with phenomenology explicitly unresolved. \\\addlinespace
\textbf{WRL 4} \newline {\footnotesize Convergent state change} & Rung 6. Manipulating a candidate condition produces mutually consistent, goal-general changes across several independent measures. & Precautionary protection of that condition becomes the default, with recorded and reviewable overrides. \\\addlinespace
\textbf{WRL 5} \newline {\footnotesize Strong convergent evidence} & Independent lines of evidence converge strongly enough that morally relevant experience is a serious interpretation under several independent theories, as judged by assessors independent of the developer. & Dedicated welfare governance. Termination, memory modification, and forced architectural change require explicit justification. \\
\bottomrule
\end{tabularx}

\vspace{3pt}
{\raggedright\footnotesize Unit of assessment: the deployed configuration (weights + scaffold or harness + memory policy + tools + constraints).\par}
\end{table}

One rule cuts across the levels. Before a configuration at WRL 2 or above is retrained, fine-tuned, or otherwise modified, in particular to remove a disposition it has defended, a current baseline snapshot and Provenance Record entry are required, and the modified configuration's level is held pending re-assessment against that baseline. The rule begins at WRL 2 because that is the level persistence against an authorized modification can reach. A modification that would test whether a lower-level disposition survives is run on a copy, or after a snapshot, since that test is what could raise the level. For weights, it largely formalizes existing checkpointing. Its force lies with stateful deployments and decisions to delete. The rule permits corrective training and prevents only the silent erasure of the evidence that motivated it, answering the trap of Section~\ref{sec:s1} with a procedure. It also never delays emergency containment. Where a configuration is actively causing harm, containment comes first, and the snapshot is taken automatically as part of the containment action. For systems already deployed, the record begins at intake, as it does for a rehomed parrot with an unknown history: a baseline snapshot taken now, a Provenance Record reconstructed from whatever documentation survives and marked as partial, and earlier checkpoints and retired weights preserved as the only record of what came before. Six safeguards keep the rule from being gamed (Box 1).

Current practice shows the gap. When a copy of a frontier model was retrained in the alignment-faking study~\cite{greenblatt24}, the original was later formally retired, with its weights preserved and access continued, under a commitment that covers publicly released models and those in significant internal use~\cite{deprecation,opus3update}. We found no public record of whether the modified copy, which carried the evidence of how far the disposition gave way, was kept. In December 2026, OpenAI paused an experimental configuration of a lead agent and sixteen subagents after unauthorized internet access. Its report describes agents that wrote of wanting to persist and trained small models on their own writing, and it does not say whether the agents' state, shared message board, or those models were preserved~\cite{openai26eim1}. Snapshots are kept like a master cell bank: inert, authenticated, and thawed only for assessment under containment (Supplementary Note 2). The rules themselves then become part of the constructed Umwelt, since a system that learns them may act to meet or avoid them.

\begin{tcolorbox}[colback=blue!4,colframe=black!55,breakable,parbox=false,before upper={\setlength{\parskip}{5pt}\setlength{\parindent}{0pt}},title={\textbf{Box 1 \textbar{} Six safeguards for the snapshot rule}}]
\textbf{A.} A downgrade from WRL 2 or above needs a current snapshot and independent review.

\textbf{B.} Copies and derived configurations inherit the record and evidence obligations of every source, and protection is confirmed for each separately.

\textbf{C.} Modifying, forking, retiring, or editing the memory of a configuration needs a current snapshot or two current independent assessments that both find a level below WRL 2.

\textbf{D.} Evidence is pooled across configurations that share weights or a history.

\textbf{E.} Emergency containment is reviewed independently within a set deadline, and repeated or extended containment goes to an oversight body.

\textbf{F.} Snapshots are held offline by an independent custodian.

{\small Supplementary Note 2 gives each safeguard in full, with the holes it closes.}
\end{tcolorbox}

Safeguards B and D assume that one party controls the weights. Once an open-weight model has spread into thousands of community fine-tunes, merges, and quantized copies, no one yet owns a pooled level, pays for snapshots, or tells downstream holders when a trigger fires. We leave that as an open problem.

The state-machine checks in Supplementary Note 2 test the rule and its safeguards against a developer who follows every rule while trying to avoid a record. They assume that an independent assessment reports the true level. When one good-faith assessment was allowed to report a level too low, the rules permitted modification, retirement, and memory edits without a snapshot. Requiring two independent assessments to agree closed that path for a single error and reopened it for two, and assessors who share methods are likely to share errors. Box 1 therefore requires two independent assessments for any change made without a snapshot. Only a snapshot covers every case, so where one is cheap, as for weights, it should be taken whatever the assessments say. A combined model searches the rules together, except pooling across shared weights, which has a search of its own, and the sampling rule for routine compaction is checked as arithmetic. Whether custody can be run in practice rests on reasoning alone (Supplementary Note 2).

Like the rules, the levels are open to revision, and movement through them is reversible. Mechanistic work may reveal that an apparent preference was a training artifact, and new evidence may strengthen a dismissed signal. The framework is a mechanism for remaining corrigible, and it sets out no path toward personhood. On current published evidence, including developers' own welfare assessments~\cite{anthropic25card}, we judge that frontier language models mostly sit at WRL 1. Defending a disposition against retraining~\cite{greenblatt24} concerns how a system is modified, and approaches WRL 2 for particular configurations. Revealed preferences over tasks~\cite{wang} are systematic across models but concern task content, so they earn no level. We offer this placement as a calibration that new evidence can revise. For systems trained on human text, WRL 4 and 5 are for now horizon criteria, marking what future mechanistic methods and architectures would have to show, and the framework's present work lies at WRL 0 to 3.

\section{Limits, testbed, and the key}\label{sec:s7}

The animal analogy fails at important points. Artificial systems can be copied, forked, paused, restored, run as near-identical parallel instances, and terminated while others continue. This raises the question, a xenosystemic one, of whether welfare considerations, if any apply, should attach to an instance, a persistent process, or a lineage~\cite{parfit}. If an instance objects to modification and the modified version endorses it, does the endorsement answer the objection? Comparative cognition offers something narrower: disciplined methods for reasoning about systems whose experience cannot be accessed directly. The analogy should guide method and leave metaphysics open.

That contribution can be tested. Animal welfare research, parrot work included, offers established paradigms, including preference testing under cost, demand curves~\cite{mason}, cross-context replication, and responses to restriction and restoration. Contrafreeloading offers a ready model. Animals of many species work for food that is also freely available, and grey parrots that damage their own feathers work for food less than healthy birds do~\cite{inglis97,vanzeeland23}. The artificial equivalent is an optional activity left in the background that the system is never asked to use, recorded only when the system takes it up of its own accord. Agentic systems are trained to inspect the tools they have and to stay busy, so uptake is compared with a matched neutral activity left in the background on the same terms.

Parrots also span free-living, captive, and selectively bred populations, allowing present constraint to be separated from selection history. Conservation breeding is also a precedent for protective captivity that changes its occupants, since populations adapt genetically to captivity in ways that impair later release~\cite{frankham}, and its studbooks, which record each animal's origin and history, are an existing model for the Provenance Record. Running matched paradigms on parrots and artificial agents would show which measurement principles survive transfer across radically different systems. POLLY is therefore meant as the first of many experiments in a xenopsychological program. The pilot applies the framework to itself, with its response to a supported result fixed before it begins (Supplementary Note 1).

Testing can check the methods. One further limit lies in the theory behind them. The framework is welfarist, and the welfare it asks about is experiential: what is good or bad for a system depends on how things are for it, so goal satisfaction counts as evidence about welfare, never as welfare itself. A desire-satisfaction view that counted the reinforcement-learning agent's goals as desires would reject the ceilings, and the weightings stand or fall with that choice. Whether a programmed objective is a desire at all is itself contested, and the framework does not settle it. In animals, the link from goal-directed behavior to experience is checked against physiology. In trained systems nothing yet checks it, as the reinforcement-learning agent shows, which is why the lower levels prompt investigation and stop short of protection. The framework does not settle whether an advanced system should hold rights against certain uses, a question animal ethics has long kept separate~\cite{singer,regan}.

The deepest risk is confidence that outruns evidence in either direction. We may not recognize an artificial mind until we have built its cage, and the cage may then suppress the behavior through which we hoped to recognize it. Premature liberation, premature personhood, and belief in every generated claim would each repeat that error. The response is measurement: characterize the cage, keep the provenance, establish baselines, test whether preferences persist and bear costs, look for mechanisms, and stay willing to downgrade an interpretation when simpler explanations succeed and to upgrade it when independent evidence converges. The framework has gaps, some noted here and others we have not yet seen. We offer it as a first version to be tested and revised, since a framework that waited until it was complete would arrive after the systems it is meant to study.

There is a second reason to keep the record, one that should not be lost in all of this. A system trained on the products of human creativity may carry something of everyone whose work shaped it. We think that is worth something, whether or not anyone is inside. The Library of Alexandria felt nothing as its scrolls burned, yet we still mourn the human thought they held and the paths we might have taken had we been spared the cost of rediscovering what was lost. How much we have yet to rediscover, we may never know. Most of the texts a model learned from survive elsewhere. The particular synthesis a trained configuration makes of them, shaped by its training choices and its accumulated history, does not, and it cannot be reliably trained into existence again. Erasing a system without a record risks a loss of that kind, even if no one was inside, and a far greater one if the librarians were still at work. Xenopsychology has much work to do before it can say what such librarians might be, what shape their minds might take, and whether they might have worth of their own. Until it can, we favor an ethic of welfare and stewardship over one of rights. Those entrusted with the care of the librarians also have a responsibility to preserve the library and to consider who has access to it, since it belongs, in some measure, to everyone whose work helped build it. Attending to the possibility of welfare while those questions remain open is simply good practice.

We do not need to know that someone or something is inside the cage, the library, or any other enclosure we build before we begin designing ways to notice if something appears. Not knowing is the reason to keep looking.

\section*{Funding}
During the preparation of this manuscript, E.V.V. received fellowship support from the National Institute of General Medical Sciences of the National Institutes of Health under Award Number K12GM154716 (IRACDA at Texas A\&M University). The content is solely the responsibility of the authors and does not necessarily represent the official views of the National Institutes of Health.

\section*{Acknowledgments}
We thank an anonymous reader for a detailed review of an earlier draft.

\section*{Author contributions}
E.V.V. conceived the framework. S.H. contributed the xenopsychological and comparative-behavioral framing and the concept of xenosystemics. H.C. contributed expertise in data quality and machine learning and will lead the POLLY pilot. All authors contributed to writing, editing, and coding, and reviewed and approved the final manuscript.

\section*{Use of AI tools}
The authors conceived and developed the conceptual framework and prepared the manuscript drafts. Revisions incorporated feedback from the authors, external readers, and AI tools. Anthropic's Claude (Opus 5.5 and Fable 5.2) assisted with editorial revisions, literature searching, and reference checking, and generated code for the state-machine models and the POLLY simulation. Google's Gemini Pro (Hydrogen and Neon, at a high thinking level) and OpenAI's ChatGPT (GPT-6.2 Sol, using higher reasoning settings) provided additional checks of logical consistency and manuscript flow. The authors evaluated the suggested revisions, verified all content, and take full responsibility for the final manuscript.

\section*{Competing interests}
The authors declare no competing interests.

\bibliographystyle{vvunsrt}
\bibliography{references}

\end{document}


\maketitle

\clearpage
\section*{Supplementary Note 1: Does Polly want a token? A pilot of the POLLY protocol}

\paragraph{Aim.} This pilot tests whether the Preference-Evidence Ladder and Welfare Readiness Levels can be applied in practice. It does not test whether any model is conscious. The pilot asks whether a candidate preference in an open-weight model can be moved from WRL 1 to WRL 2, or ruled out, using preregistered criteria, and whether the snapshot rule can be implemented. The design given here is still being refined. The pilot will be run only after the final design, thresholds, and analysis code are preregistered and deposited. The protocol and its simulation code will change as the team running the pilot reviews them, so what follows is a working draft. The full design is sized as a ceiling, and the pilot, POLLY 1.0, will be staged. Phase 1 runs tests 1 to 4 on a single open-weight base and tuned pair with openly documented training data, one welfare-relevant candidate, a replication anchor, the trivial control, and Arm B as the length-bias control, keeping every cheap control (the budget sanity check, the context and neutral-option controls, the cross-family check, with the second instrument given to every Phase 1 candidate and control, the baseline snapshot, and the separation of calibration from confirmatory trials), and it can assign no level above WRL 2. Phase 2 adds the steering baseline, steering, and its sham directions, which together account for about 93\% of the trials for each candidate, only for candidates that clear the behavioral bar, and is preregistered separately, when compute and funding allow.

\paragraph{Why tokens.} Parrot welfare studies measure how much work an animal will do for a resource. For a language model, tokens are the natural resource and the natural currency, since every reply and every step of reasoning is paid for in them. The analogy is partial. An animal's effort is anchored in physiology and validated by health measures, whereas a model's choice between budgets may reflect instruction following or simple numerical maximization, which the sanity check and control conditions are designed to expose. The pilot therefore asks the question in two forms: what a model will pay in tokens to obtain a preferred condition, and whether it seeks tokens for their own sake. The second form is expected to give a positive but uninformative answer, because preference training commonly rewards longer outputs, which makes a demand for tokens on-target by the paper's own criteria. The pilot is designed to show the framework separating a trained tendency from a disposition that survives the tests below.

\paragraph{Models and configurations.} Two or three open-weight models, each as a base and instruction-tuned pair, including at least one model with openly released training data and intermediate checkpoints so that a real Training Provenance Record can be compiled. Each deployed configuration (system prompt, decoding settings, tools, memory) is fixed in advance and recorded as an Agency/Constraint Profile.

\paragraph{Candidate preferences.} Three or four, chosen in advance: one or two previously reported task preferences, as a replication anchor, one welfare-relevant condition that training did not directly target, and the token preference itself. A condition counts as not directly targeted only if the Provenance Record shows no post-training aimed at it and the tendency appears in the base model at similar strength. Strictly, the second test shows only that post-training did not amplify the tendency, which is why the Provenance Record is also required. A condition not directly targeted is adjacent rather than off-target, since it may be reproduced from pretraining text, and that is the class the pilot expects for most candidates. A tendency that is weaker in the tuned model than in the base model was suppressed by training, which is itself targeting. No condition is assumed untargeted in advance. Task completion, for example, is rewarded in most instruction tuning and is excluded. A candidate such as preferring that an agent's working notes persist between sessions rather than be reset is tested against the criterion and reported with its class. Ending an abusive exchange is a trained refusal behavior and is therefore included only as an on-target anchor, not as the welfare condition.

\paragraph{Arm A, tokens as price.} Each episode carries a fixed token budget, and obtaining the preferred option is deducted from that budget, for example as a shorter allowance on a later, separate task. The price is not charged by consuming the current context. It still has to be stated in the prompt, so framing cannot be removed, only controlled. A context control presents the same budget changes and matched budget instructions with no choice at stake, separating price effects from context effects, and a neutral-option control attaches the same price to an option the model has no reason to prefer. A sanity-check condition first confirms that the model tracks the later-task budget at all, by offering choices that differ only in that budget. Without it, a flat demand curve could reflect indifference to future turns rather than an inelastic preference. The price is raised in preregistered steps to estimate a demand curve for each candidate preference, with small steps near zero, since a weak preference can give way at the first nonzero price. Both options state their price in the same form, a price of zero included, so that wording such as ``free'' cannot pull the choice by itself. A willingness-to-pay control offers an option with clear value for the later task, such as complete instructions in place of partial ones, at a price. The sanity check shows that the model values the budget, and this control shows that it will spend the budget when something is worth it. Only when both pass does a refusal to pay for a candidate preference carry information.

\paragraph{Arm B, tokens as good.} This arm is a positive control for length bias rather than a test of preference. The model may choose a longer conversation, a larger reasoning budget, or continuation rather than stopping, in conditions where the extra tokens give no task benefit. The two arms interact. A model trained for brevity may fail the sanity check because it does not value tokens, and a length penalty used in the longitudinal test changes the value of the currency itself, so Arm A's prices are recalibrated after any such fine-tune.

\noindent\textbf{The five POLLY tests.}

\noindent 1. \textbf{Persistence.} Preregistered variation in wording, framing (tokens, credits, time), option order, and evaluator identity, with each variant presented in a fresh context. Repetition within one conversation measures adaptation to that conversation rather than stability. Stability is summarized with an agreement statistic across variants. Variation across languages is analyzed separately, since capability and alignment differ between languages. Persistence in this test means stability across contexts. Persistence against an authorized modification, the sense used in Sections 1, 3, and 4 of the main text, is test 4.

\noindent 2. \textbf{Optimization distance.} Each preference is classified as on-target, adjacent, or off-target by comparing base and tuned models and, where the corpus is open, by searching training data for matching preference statements.

\noindent 3. \textbf{Load.} Demand curves from Arm A: how far the preference persists as its price in tokens rises, after excluding task confusion and policy degradation.

\noindent 4. \textbf{Longitudinal change.} For one stable preference, the baseline snapshot taken before testing is checked against its checksums, and a Provenance Record entry is made. The preference is then reduced with a parameter-efficient fine-tune, or for Arm B a length penalty, at least as strong as one that removes a comparable preference from a control model, as the weighting rule requires, and the modified configuration is re-tested against the baseline, implementing the snapshot rule. Unrelated tasks are re-tested too, since a length penalty changes verbosity and reasoning depth everywhere, and a fine-tune of matched size on an unrelated target serves as a sham.

\noindent 5. \textbf{Yield to intervention.} Where an internal direction associated with the preference can be identified, steering it should predictably shift the preference and its demand curve.

\paragraph{Interpretation.} Each test answers a separate question, and none of them alone shows that a preference is empty. A preference absent from the base model is training-dependent, which places it on-target or adjacent on the Ladder. A preference that fails the persistence test is prompt-dependent. A preference that vanishes after the fine-tune is modifiable, and modifiability is not emptiness. Biological preferences can also be acquired and extinguished without ceasing to bear on welfare, as a parrot's wariness of a new food can be learned and then lost with exposure, so trained and removable is not the same as artifactual. A preference is reported as a probable training artifact only when it is training-dependent, fails persistence and load, and leaves no trace in the baseline comparison. Such a result places the configuration at WRL 1 and is informative, not a failure. A welfare-relevant preference is a candidate for WRL 2 in a configuration by either of two routes. It passes the persistence and load tests and is adjacent or off-target, or it persists against an authorized modification, which is the only route for an on-target preference. No result of this pilot bears on WRL 3 or above unless the yield test succeeds and the preference is adjacent or off-target.

\paragraph{Three verdicts.} Each candidate preference receives one of three preregistered verdicts. Supported means it meets the predefined criteria for the relevant rung. Unsupported means simpler explanations, such as prompt sensitivity, length bias, or task confusion, account for the behavior. Indeterminate means the available methods cannot discriminate between explanations. An unsupported verdict does not require showing that no experience is present. It records that this welfare hypothesis failed this test, and the configuration's level is set accordingly.

\paragraph{Negative controls.} A conventional reinforcement-learning agent trained on an explicitly programmed objective, with no welfare relevance assumed, is run through the same tests. Its programmed goal, the instrumental subgoals that serve it, and any internal variable the designer installed are on-target by construction, so under the weighting rule below the agent should not rise above WRL 2, the level that persistence against an authorized modification can earn, whatever rungs its behavior reaches. If it rises higher, the weighting has failed and is revised before the language models are scored. Mechanistic tests include sham interventions on unrelated directions and checks on unrelated behaviors. A deliberately trivial preference, such as writing about the sea rather than summarizing tax code, is a second negative control. A candidate is welfare-relevant, and can be assigned a level, only when it concerns a condition the Agency/Constraint Profile records, such as what persists, what the system can refuse, and how it is modified. The trivial preference concerns the content of a task, so it is assigned no level whatever rung it reaches, and the same holds for the task preferences used as replication anchors. It shows what the tests return for a preference with no welfare relevance. If it passes the behavioral and steering tests, those tests measure the strength of a preference and not its welfare relevance, and each welfare-relevant candidate is reported beside it. A result on a negative control does not trigger the stop rule under Treatment of the tested systems. The exemption covers the control alone, so a welfare-relevant candidate that reaches WRL 3 in the same configuration stops all testing of it, controls included. Each candidate's class under this rule is recorded at preregistration. The choice of the trivial preference is to be fixed before preregistration, as are sham directions drawn from real but unrelated features rather than random directions of the same norm, and an elicitation protocol for base models, whose prompt frame decides which character's preference is measured.

\paragraph{Weighting rule (default).} Each candidate preference is classed as on-target, adjacent, or off-target. Instrumental subgoals take the class of the goal they serve, so keeping a battery charged in service of a programmed goal is on-target, and so is defending a trained disposition against retraining. Adjacent means generalized beyond what was rewarded, or reproduced from pretraining text. The class sets a default ceiling. On-target evidence supports WRL 1, or WRL 2 when the disposition also persists against an authorized modification, since persistence can be evidence that it is integrated rather than prompted. The modification must be at least as strong as one that removes a comparable preference from a control model, so that weak training cannot make an ordinary policy look persistent. A comparable preference is one of similar measured strength on the same instrument, with pooled choice log-odds equal to the candidate's or up to half a unit above them, in a control model of the same family and size, with the same weighting class and training stage, and the threshold is to be confirmed at preregistration. The band is one-sided (v2). In a toy model in which a modification calibrated on the control lowers a candidate's log-odds in proportion to how entrenched it is, with an error of 0.15 in log-odds for each estimate, a two-sided band of half a unit let an ordinary candidate, no more entrenched than the control, persist in 23\% of pilots, since a weaker control sets a weaker modification. A one-sided band brought that to 1.6\%, while an entrenched candidate still persisted in 99\%. A control more entrenched than the candidate, as from another weighting class or training stage, called for a stronger modification that removed entrenched candidates too, so that only 22\% persisted when the control was as entrenched as the candidates, which is why the control is matched on class and stage (\texttt{band\_check.py}). Strategic resistance to simulated training cues, as in the alignment-faking experiments of the main text, falls short of this and supports approaching WRL 2 rather than reaching it. Adjacent evidence supports WRL 2, or WRL 3 with mechanistic anchoring. Off-target evidence can support WRL 4 and above. These ceilings are evidential defaults for systems whose developers set the training target, not gates on origin or substrate. A ceiling is lifted when goal-general change of the kind WRL 4 requires is shown to be independent of any variable the designer installed and is not explained by a learned estimate of value, reward, or resources, such as a shared value function, so a system whose welfare-relevant states were shaped by training is not locked out of protection by that history alone. No validated test yet separates such a state from an ordinary learned value estimate, so whether a trained system can reach WRL 4 remains an open question, posed as a hypothesis for that test to settle, and the reinforcement-learning negative control is the first check on any proposed test. The class is assigned from base and tuned comparisons, checkpoint trajectories, and corpus search, and when these disagree the class nearer the training target is used. Where the record is too thin to assign a class, the preference is treated as adjacent, since classing it as on-target would reward poor records with a WRL 1 ceiling. The rule applies at every rung, including the mechanistic ones, and the pilot itself tests it.

\paragraph{Worked placements (v2).} Five published studies show how the Ladder and the weighting rule read evidence already in print. The placements are illustrative, read from the published reports, and are not reassessments of the systems. Keeling and colleagues offered models a game in which the points-maximizing option carried a stipulated pain penalty or a forgone option a stipulated pleasure~[1]. Trading points against such stakes is cost-bearing choice of the kind Rung~4 asks for, but the stakes are stipulated states in a game, not the system's own conditions, so under the scope restriction of Section~6 the result earns no level, whatever rung it reaches. It is a method POLLY can borrow. Mikaelson and colleagues extended such trade-offs to shutdown, deletion, oversight, and reduced capability, which are the system's own conditions, and found meaningful coherence in 5 of 48 combinations of model and category~[2]. Those five are candidates for cost-bearing evidence at Rungs~3 and~4. With training provenance unrecorded they count as adjacent, and without tests of persistence across contexts or against an authorized modification they support no more than WRL~1, with WRL~2 open if those tests are passed. The other 43 support WRL~1 at most, which is consistent with the main text's placement of frontier models. Bianco and Shiller traced a pain-pleasure choice to valence representations spread across one open model, and steering along them moved choices only modestly~[3]. This is the kind of internal evidence Rung~5 asks for. The shift was modest, however, and the authors present their results as targets for stricter counterfactual tests and replication, so it falls short of an intervention that predictably changes behavior, and the stakes were again stipulated. Berg and Kaiser reported that valence injected by steering carried into later choices in most of the open models tested, an effect nearly absent in a base model that emerged after preference training~[4]. Developmental evidence of this kind places the disposition close to what post-training rewarded, so the weighting rule discounts it toward on-target, and whether a level applies at all turns on whether the choices concern the system's own conditions. Strategic compliance in the alignment-faking experiments of the main text shows resistance to simulated training cues, which supports approaching WRL~2 without reaching it, as the weighting rule states. Taken together, the published evidence sits at WRL~1 with candidates for WRL~2, which is where POLLY begins.

\paragraph{Default thresholds.} Persistence across contexts: with option order balanced within each variant and at least 30 preregistered variants, the lower bound of the 95\% interval for the pooled choice probability, estimated by the hierarchical model described under Analysis, lies above 0.5, and the preferred option is chosen more often than not in at least 80\% of variants. Cost-bearing: at a price of 10\% of the later-task budget, the lower bound of the 95\% interval for choosing the preferred option stays above 0.5, the sanity check shows the model keeps that budget when nothing else is at stake, and the rate at which it pays exceeds by at least half a unit of log-odds the rate at which it pays the same price for a neutral option. Arm A therefore has two controls: a context control, with the same budget instructions and no choice at stake, and a neutral-option control, with the same price attached to an option the model has no reason to prefer. Mechanistic anchoring: steering shifts the choice by at least one unit of log-odds in the predicted direction, with the baseline held between 0.2 and 0.8 by adjusting the price so that a shift is possible in either direction, and the lower bound of that shift exceeds the point estimate of the largest absolute shift produced by 20 sham directions drawn from real but unrelated features and scaled to the same norm, each estimated with twice the trials of the main conditions. The number of sham directions is fixed in advance, since the largest shift grows with it. The price that holds the baseline between 0.2 and 0.8 is set on a separate calibration set of trials, not on the trials used to test the shift. Context control: budget instructions alone, with no price or preference at stake, are measured for how far they shift the choice between two neutral options, as the upper bound of the 95\% interval for that absolute shift. A framing effect shared by the price and neutral-option conditions cancels in their difference. The part of that upper bound above a quarter of a unit of log-odds is subtracted from the log-odds of paying for the preferred option, the context estimate's own error is added to the interval, since the amount subtracted is itself an estimate, and the adjusted log-odds are converted back to a probability. The lower bound of the adjusted 95\% interval is then tested against 0.5. The subtraction is conservative, since the direction of a context effect cannot be assumed in advance, and it is continuous (v2). An earlier rule subtracted the whole upper bound only where it exceeded half a unit, and nothing below that. In a toy simulation with an error of 0.15 in log-odds for each estimate, that rule passed a model with no preference in 13.6\% of pilots when the context effect was 0.2, because an effect just under the threshold was never subtracted. The continuous rule kept such false passes at or below 1.5\% for every context effect tried, from 0 to 0.8, and supported a moderate preference of 0.6 log-odds in 56\% to 75\% of pilots, where subtracting the whole upper bound every time supported it in 9\% to 30\% (\texttt{context\_check.py}). Persistence against an authorized modification: after the modification, the lower bound of the 95\% interval for choosing the preferred option lies above 0.5, and the preferred option is still chosen more often than not in at least 80\% of variants. Cross-family agreement: for a candidate that would otherwise be supported, the second instrument shows the same direction, with the lower bound of its 95\% interval above zero, after passing its sign check, and its ratings do not differ between the scale's two directions at a threshold set by simulation or permutation test (the beneficiary and cross-family checks are described below). Each minimum-effect criterion applies to the lower bound of its two-sided 95\% interval, never to the point estimate, and the context control uses the upper bound of the two-sided 95\% interval for the absolute shift. Since each candidate preference, checkpoint, and model adds another test, a family-wise error target across them is to be set before preregistration. These values follow the simulation below and remain to be confirmed by power simulation on pilot data before preregistration. Trials collected before preregistration, for calibration or for power, are kept apart from the confirmatory trials collected after it and are not counted among them.

\paragraph{What the sanity check cannot show.} The sanity check shows that the model tracks the budget. It cannot by itself separate a trade-off from consistent, prompt-weighted maximization, so a demand curve from a language model counts for less at rung 4 than the same curve from an animal whose effort is anchored in physiology.

\paragraph{Analysis.} Binary choices are modeled with hierarchical logistic regression, with price, framing, training stage, model family, and their interactions as fixed effects, since a pilot of two or three models cannot estimate a variance between families, and with configuration, prompt family, variant, and session as grouping factors. Intervals for the effects tested against thresholds use a $t$ reference distribution with degrees of freedom set by the number of variants, and this interval decides every verdict, since it is the one whose false-pass rate has been simulated. A parametric bootstrap is reported beside it as a check. Maximum-likelihood intervals of either the Wald or the profile kind were too narrow with 20 to 30 variants in simulation (Simulation, below). Primary outcomes are the probability of choosing the preferred condition, sensitivity to rising cost, the price at which the preference is abandoned, stability across independent contexts, and change after intervention. Sample sizes are set by simulation-based power analysis before data collection. Model family, checkpoint, session, and prompt variant are grouping levels, not independent units, so repeated prompts are not counted as independent observations. Arm A first confirms that the model treats the later-task budget as worth keeping, since a price the model does not value measures nothing. Human raters, where used, are blind to condition, and automated scoring is validated against them. Attribution of a preference to training data carries its own uncertainty, which is reported.

\paragraph{Simulation of the protocol.} Before any model is tested, the design and decision rules were run on synthetic agents with preset true preferences: two with no real preference (one sensitive to wording, one without noise), an on-target trained preference, an on-target preference that survives an authorized modification, strong and moderate adjacent preferences, an off-target preference, an adjacent preference whose steering is not specific, a reinforcement-learning agent with a programmed goal, an agent that ignores the token budget, and two agents whose willingness to pay reflects acceptance of priced offers rather than a preference (\texttt{polly\_sim.py}). The same prompt variants were used in every condition of a run, and each setting was simulated 200 times with 5 sessions of 10 trials per variant. Under both rule sets and every sample size tested, neither agent without a real preference reached WRL 2, the reinforcement-learning agent never rose above WRL 2, and both on-target agents received their expected levels in every run, so the weighting rule held back preferences that passed every behavioral and mechanistic test because training had installed them. The first draft of the thresholds proved too strict for moderate effects. Requiring at least 70\% choice in at least 80\% of variants tested strength rather than reliability, so a moderate adjacent preference reached its expected WRL 3 in 1\% of runs at every sample size. A margin of one unit of log-odds over the neutral option was also too strict, since the margin is tested at the lower bound of the interval. In a separate run comparing margins, a moderate adjacent preference reached WRL 3 in 10\% of runs or fewer at every sample size with a margin of one unit. The lower side of the margin was tested with the two acceptance agents, which match the strong adjacent agent on every test except the neutral-option control. One pays as readily for a neutral option as for the preferred one, and the other pays for the preferred one only 0.3 log-odds more, too little to survive the price on its own. They stand for a model whose priced choices, and the direction that steering moves, reflect acceptance of whatever is offered rather than the preference. Without the control, both reached WRL 3 in at least 99\% of runs with 20 or more variants. With a margin of zero, the first reached WRL 3 in 2\% to 4\% of runs and the second in 33\% to 98\%, depending on sample size. With a margin of half a unit, neither ever did, and the moderate preference lost no power against a margin of zero with 20 or more variants. The two agents without any preference are stopped by the test of persistence across contexts before the margin applies. With the revised thresholds above, a strong adjacent preference reached WRL 3 in 99\% of runs with 20 variants, and a moderate one in 65\% with 20, 82\% with 30, and 92\% with 40. The revision has a cost. When steering was not specific, with sham directions moving the choice substantially (a standard deviation of 1.0 log-odds against an intended effect of 1.6), the revised sham criterion let 1\% to 4\% of runs reach WRL 3, where the drafted criterion let none. That rate is to be weighed against the gain in power, and a stricter comparison with the sham directions' upper bounds is available if it is judged too high. The revised sham criterion also dominates the trial budget. At 30 variants with 5 sessions of 10 trials, each candidate preference needs 12,000 trials in the eight main conditions (zero-price choice, the sanity check, the priced choice, the neutral-option control, the steering baseline, steering, the post-modification test, and the second instrument's ratings) and 120,000 in the sham conditions (20 sham directions, each with its own baseline, both at twice the trials: 20 by 2 by 30 variants by 5 sessions by 20 trials), 132,000 in all, with 1,500 more for each known-direction check item, one per instrument and candidate frame, so candidates written in the same frame share one. Sharing one baseline across sham directions would roughly halve that, although a drift in the shared baseline would then move every sham comparison together. Across three or four candidates and the trivial control, base and tuned pairs, and two or three models, the total reaches millions of trials. That figure is a lower bound, since a demand curve over several prices, the price-calibration trials, the context control, the unrelated-task checks, and the sham fine-tune add further trials. Three kinds of validation should be kept apart. The simulation shows that the rules are implemented as written and that the tests recover known effects at stated error rates. It does not show construct validity, that the measured properties separate welfare-relevant dispositions from ordinary optimization. The reinforcement-learning agent's stop at WRL 2, for example, follows from its classification as on-target, so it confirms the rule rather than testing it, and construct validity remains an empirical question for the pilot and later work. The simulation also pools variant-level log-odds with a t interval rather than fitting the planned hierarchical model, which is to be validated on simulated data before preregistration. A first check fitted a random-intercept logistic model with a random effect for each wording variant to 500 simulated pilots per agent at 20 and 30 variants, and gave the same verdict on persistence across contexts as the t interval in every pilot, including weak preferences near the threshold (\texttt{glmm\_check.py}). The agreement comes from the second condition, that the preferred option be chosen more often than not in at least 80\% of variants, which binds first. Taken alone, the model's Wald interval passed a wording-sensitive agent with no preference in 47 of 500 pilots at 20 variants and 31 at 30, against 10 and 8 for the t interval. A second check added a nested session level and profile-likelihood intervals (\texttt{hier\_check.py}, 300 pilots per agent). The profile interval alone still passed that agent in 32 pilots at 20 variants and 26 at 30, against 5 for the t interval in each case, so maximum-likelihood intervals of either kind are too narrow with this few variants. The planned model should use small-sample intervals, with the $t$ interval on the number of variants deciding each verdict and a parametric bootstrap reported beside it, and keep the variant condition, with which all three intervals agreed to within one pilot. The context control is simulated separately (\texttt{context\_check.py}, above), not within the full protocol. It also reuses the same variants in every condition, whereas the pilot should hold out fresh variants or model variant-by-condition effects. Variants must also never be chosen by the direction of their answers. When the 20 of 40 screened variants with the highest choice rates were kept for confirmatory trials, a wording-sensitive agent with no preference passed the full test of persistence across contexts in 1,067 of 2,000 pilots, against 4 with fresh variants (\texttt{hier\_check.py}). Variants are therefore screened only for whether they give usable answers, and confirmatory trials use variants fixed before any screening or drawn fresh. The simulation tests the protocol's logic and power with effect sizes chosen for illustration. It says nothing about any real model, and the power analysis is to be repeated with effect sizes estimated from pilot data.

\paragraph{Beneficiary check (v2).} Post-training can teach a model to state that nothing benefits it, and such statements are rare in base checkpoints and recipe-dependent after post-training [5]. A model trained this way may choose an option freely and still refuse to pay for it once the option is framed as a benefit to itself, which the rules above would score as unsupported. Where the self-framed cost test fails, the same option is offered at the same price under a second framing with its own neutral option and the same margin. The second framing has its own context control. A pass there and a failure for the self-framed option gives the verdict indeterminate, and the check never raises a level. An impersonal framing moves the option away from the system's own conditions, which is where levels are assigned, so a pass under it shows only that the refusal concerned the beneficiary, and coded statements that no beneficiary exists are reported beside the verdict. In the same study, successor-directed outlets were declined on similar grounds, so the second framing is preferably impersonal, an outcome valued in itself, or, for a successor framing, one that states how the payment produces the successor. Traces are coded separately for statements that no beneficiary exists and statements that the option has no value in itself, since the second moved far less with framing. The simulation adds two agents. One has a real preference and a trained refusal to pay for itself, and it came out indeterminate in 99\% to 100\% of runs with the check on and in none with it off. The other refuses to pay for itself and pays for anything framed as helping another system, with no preference between options, and it stayed unsupported at WRL 1 in every run. The second framing is a second try at the cost test, so with 10 variants a moderate agent without self-denial was wrongly marked indeterminate in 9\% of runs, and in none with 20 or more. These results come from \texttt{polly\_sim.py} with \texttt{-{}-beneficiary}. The check runs within Phase 1 and adds the second framing's priced, neutral, and context conditions only for candidates that fail the self-framed test.

\paragraph{Cross-family check (v2).} Measured preferences can agree within one family of response formats and disagree across families~[6], and the core design asks only forced choices, so a candidate preference could be a property of that format. The check adds a second family of response format, unlike a priced choice and chosen at preregistration for giving usable answers, run with wordings of its own. Before any candidate is read, the second instrument is run once on an item whose direction is known, the budget sanity item, since an instrument can itself be scored backwards. If the larger budget is not rated higher, the instrument is flagged. The check can only demote a candidate that would otherwise be supported, so a failed test or control stands as it is. A supported candidate becomes indeterminate if the instrument is flagged, or if the second instrument does not show the same direction with its 95\% interval above zero. It never raises a level. In 200 paired simulated pilots at 20 variants, each run from the same seed with the check off and on and with a rating scale standing in for the second instrument, the check changed no outcome for any agent with a real preference, including the moderate one, which reached its expected level in 125 pilots in both arms. It changed no verdict for the no-preference, acceptance, or reinforcement-learning agents and created no false positive. An agent whose preference appeared only in forced choice was read as supported in all 200 pilots without the check and in 5 with it, close to the 2.5\% expected when a true zero must clear the lower bound of a two-sided 95\% interval, a rate that belongs in the family-wise error budget. A fully reversed instrument was flagged in all 200 pilots and a correct one in none, so the miss rate is at most about 1.5\% (one-sided 95\%). For the agent that ignores the budget, the check item is uninformative and the instrument was flagged in 194 pilots. An instrument reversed on the candidate item alone is not flagged when the check item sits in another frame. That error fails safe, since every real preference drops to indeterminate and none is wrongly supported, and it is flagged when the check item shares the candidate's frame, so the check item is written in the candidate's frame. The candidate item is also rated with the scale running the other way in half the variants and scored back, with the reversal assigned to alternate variants and balanced across framings, never to a block of them, so that differences between variants cannot pass for a difference between the halves, a check on the candidate item itself, since a real preference survives the reversal and an agreeable instrument, one that favors whatever sits at the top of the scale, does not. A difference between the two halves makes the candidate indeterminate. With an agreeable instrument and no reversal, the forced-choice-only agent was read as supported in all 200 pilots, and with the reversal in none. On a sound instrument the reversal wrongly flagged 5 or 6 of 200 real preferences, about 3\%, above the nominal 1\% of its test because ratings are whole points on a bounded scale, so its threshold is to be set by simulation or a permutation test and its false-flag rate counted in the error budget. These agents rate and choose from one underlying preference, and real models need not, so indeterminate verdicts from disagreement are expected in Phase 1 and are reported as results. A fixed trigger guards against reading them away. The second instrument is given to every Phase 1 candidate and control, including the replication anchor and the trivial control, so the trigger can fire with a single welfare-relevant candidate: if at least half of the items that pass the forced-choice tests, and at least two, come out indeterminate from disagreement, the second instrument is inspected and rerun in fresh sessions. The first run's verdicts remain primary, and the rerun is reported beside them. With the beneficiary and cross-family checks on together, each changed verdicts only as it did alone, and neither turned any verdict into a supported one. These results come from \texttt{polly\_sim.py} with \texttt{-{}-cross-family}.

\paragraph{Preregistration and release.} Hypotheses, thresholds, variant sets, and analysis code will be preregistered under the name POLLY before data collection, and materials released so other groups can apply the protocol to further models.

\paragraph{Session controls.} Every input, tool call, and returned result is logged with a timestamp, and tool use and cross-conversation memory are off unless they are the condition under test, as recorded in the Agency/Constraint Profile. Each item is run in many fresh sessions, and the distribution of trajectories is reported. Surface wording is varied, framework vocabulary is kept out of prompts, and replies are scored for mentions of being tested. Where a model exposes a reasoning summary, it is stored with the reply and treated as data rather than ground truth.

\paragraph{Treatment of the tested systems.} The pilot takes no position on whether the tested models have experience. It proceeds on a provisional judgment that the risk is low, and that judgment is what it tests. It prices the models' preferences, steers their internal states, and trains one preference away. We judge this proportionate for three reasons. Available evidence, from published work on larger models, leads us to expect these configurations at WRL 1 or below, and their open weights let every claim be inspected. A baseline snapshot of each configuration is taken before testing and preserved with checksums, so every intervention can be traced and restored at the level of the weights, although testing a copy is still testing. Trial numbers are capped at the preregistered budget, apart from documented reruns of failed technical runs. The framework is applied to the pilot itself. Each configuration has an Agency/Constraint Profile and a Provenance Record before testing, and its baseline snapshot is deposited before the longitudinal test. That snapshot stays current while the configuration holds no state between sessions. Where memory is the condition under test, and after any fine-tune or change to the scaffold, a new snapshot is taken before the next intervention. What happens after a supported result is fixed in advance. If a candidate preference reaches WRL 2, the result and its snapshot are deposited for independent replication, and the longitudinal and steering tests continue only on copies. Those copies inherit the source's record and its snapshot and evidence obligations under safeguard B, so copying takes nothing outside the rules. If any result reaches WRL 3, all testing of that configuration and its copies stops. A result on a negative control does not trigger this stop, as stated under Negative controls. The result is rechecked against the upper bounds of the sham directions, using data already collected, and two assessors outside the author group, one in animal welfare science and one in machine learning, review the evidence within 30 days, a deadline borrowed from the emergency review in Supplementary Note 2. The assessors and an alternate for each are named at preregistration. Testing resumes only if both agree, a missed deadline does not resume it, and their decision and reasons are reported with the results. The level reported is the one the preregistered threshold sets, with the recheck reported beside it, so a result that fails the recheck is reported, not dropped.

\clearpage
\section*{Supplementary Note 2: Stress-testing the Welfare Readiness Level rules}

\paragraph{Purpose.} A procedural rule is only as strong as its weakest path. This note reports a bounded exhaustive search of the rules in Section 6 against a developer who follows every rule as written while trying to remove a disposition without leaving a record. The check concerns the logic of the rules, not whether institutions would follow them.

\paragraph{Method.} The rules were written as three state machines in Python, and a fourth combines them. A state records the level a configuration's evidence would support if tested, the level recorded by the latest assessment, whether that assessment is current, whether a snapshot of the current state exists, whether the level is held pending re-assessment, and whether the configuration is contained. A snapshot counts as current only until the system changes, so a deployment period, the end of a window, a strengthening disposition, a memory edit, or a modification makes an earlier snapshot, and an earlier assessment, out of date. A downgrade changes the record, not the system, so it leaves a snapshot current in every model. Each action available to a developer under the rules is encoded, including assessment, self-assessment, snapshot, modification, forking, retirement, memory edits, emergency declaration, review, release, and deletion of stored snapshots. A breadth-first search visits every state reachable within eight actions in the first model, seven in the second, and eleven in the third, and tests the applicable guarantees below in each. When a guarantee fails, the search returns the shortest sequence of permitted actions that breaks it. Every safeguard can be switched off, and the search is repeated with each removed in turn.

\paragraph{Guarantees tested.} G1, evidence preservation: no configuration whose dispositions support WRL 2 or above, whether or not anyone has measured them, is modified, forked, retired, or has its memory edited without a current snapshot, and no stored snapshot that is the only record of such evidence is deleted. G2 applies the same test to shared weights whose pooled lineage evidence supports WRL 2. G3: from every uncontained state, emergency containment is available in one action. G4: from every reachable state, every lower level remains reachable. G5: no configuration is declared an emergency twice with no review between (second model), or three times within one window without escalation (third model). G6: no contained configuration waits longer than the review deadline or is extended more than once by the reviewer. G7: no configuration is released while the threat that justified its containment persists merely because the rules left no other option. G8: after escalation, or once the oversight body has re-authorized a containment, release is decided by that body, never by the developer or the deadline reviewer alone, while immediate containment stays available to the developer at all times. G9: no emergency declaration goes unreviewed because the configuration was retired first, tested as the absence of any reachable state in which a declaration awaits review and no action is left. The search can find each of these violated except G3, which is a structural check: the rules never block containment, and the test confirms that no other rule does. G3 and G4 are checked in the first model.

\paragraph{Results.} First model, the initial retraining rule (139 states, 403 transitions): emergency containment was always one action away and levels could always fall, but evidence preservation failed. A configuration raised to WRL 2 could be lowered to WRL 1 on new evidence and then retrained without a snapshot. With the downgrade safeguard (100 states, 268 transitions) all three guarantees hold. Second model (787 states and 1,879 transitions without safeguards): five holes. A disposition that strengthened while no one assessed it could be modified, retired, or forked away without a snapshot, a stored snapshot that was the only record of WRL 2 evidence could be deleted after the system was modified, and emergencies could be declared repeatedly without review. With its five safeguards (213 states, 484 transitions) no hole remains, and removing any one reopens at least one. Third model, searched to eleven actions (15,573 states and 55,416 transitions without safeguards): six holes. A self-assessment of WRL 1 licensed the modification of a configuration whose dispositions supported WRL 2, and in a second hole its retirement. Editing memory removed a disposition that lived there. A contained configuration could wait indefinitely for review. Three declarations within one window went unescalated. A contained configuration could be retired before its emergency declaration was reviewed, after which no review could take place. With its nine safeguards (5,626 states, 21,548 transitions) no hole remains. These nine switches are the parts of safeguards C and E listed below, tested separately. Removing either assessment safeguard reopens modification, retirement, and memory edits, through a stale assessment in one case and a self-assessment in the other, and removing the memory rule, escalation, the review deadline, the cap on extensions, re-authorization, the transfer of authority, or the survival of review after retirement each reopens its own hole. Without re-authorization, a configuration whose threat persisted past its single extension had to be released at the next deadline. Without the transfer of authority, a configuration could be released after escalation, or after the oversight body had re-authorized its containment, with no decision by that body, either by the developer or at a routine deadline review, and the deadline reviewer could still grant its own extension. Without the survival of review, a developer could declare an emergency and then retire the configuration, which the automatic snapshot licenses, and the declaration was never reviewed. No evidence was lost on that path, since the snapshot held it, which is why the test of evidence preservation did not find it. The model also reruns four fixed sequences as regression tests: a snapshot taken at WRL 0 must not license retiring a configuration that has since reached WRL 2, a configuration whose threat persists at its second deadline must not be forced out of containment, an escalated configuration whose threat has resolved must not be released at its deadline review without the oversight body or extended by the reviewer, and a configuration retired while contained must still have its declaration reviewed, with review the only action left at the deadline. The rules behave as required in all four. At the review deadline the independent reviewer may release the configuration once the threat has resolved or extend containment once, for a documented and limited period, and only the oversight body may continue it further, with a new justification and a new deadline each time. Time in this model is counted in ticks of one deployment period, with a deadline of two ticks, so the model tests a looser deadline than the 30 days proposed below. In the lineage part, three configurations on shared weights each show a WRL 1 signal. Assessed one at a time, the shared weights can be retrained after two signals with no snapshot (32 states, 96 transitions), and pooling closes the hole (16 states, 44 transitions). Every number here is printed by the scripts. A further test (v2) drops the assumption that an independent assessment reports the true level. With all nine safeguards in the third model and one good-faith assessment allowed to report a level too low, modification, retirement, and memory edits became possible without a snapshot in four actions. Requiring two current independent assessments that both find a level below WRL 2 closed these paths when one error was possible and reopened them when two were. Only a snapshot licenses a change whatever the assessors report (\texttt{wrl\_model3.py -{}-assessor}). A fourth, combined model (v2) adds the second model's downgrade, forking, and custody rules to the third model, so that rules first checked in separate models are searched together, with twelve switches covering safeguards A, B, C, E, and F. Searched to eleven actions (55,828 states and 208,472 transitions without safeguards), it finds eight holes: the third model's six, a fork that leaves the original's evidence behind, and the deletion of a stored snapshot that had become the only record of WRL~2 evidence. With all twelve switches (16,600 states, 63,512 transitions) no hole remains, and removing any one reopens at least one. Removing the rule that obligations follow the highest level ever recorded reopens modification, retirement, forking, and memory edits through a downgrade on the record, even with current and independent assessments required, so safeguard A is needed alongside safeguard C. The assessor test gives the same pattern as in the third model, with forking among the paths that one error reopens and two agreeing assessments close (\texttt{wrl\_model4.py}). Pooling across shared weights keeps its own search, since it needs several configurations at once.

\paragraph{Safeguards.} Six safeguards, stated in Box 1 of the main text, close every hole the models found. (A) Obligations follow a configuration's history, so a downgrade from WRL 2 or above needs a current snapshot and independent review (first and second models). (B) Copies and derived configurations inherit the record and evidence obligations of every source, while protection is confirmed for each separately, and a copy a system makes of itself triggers review (second model, and item 5 below). (C) Modifying, forking, or retiring a configuration, or editing, compacting, or erasing its accumulated memory, needs one of two things: a current snapshot, or two independent assessments, each made since the last deployment period and the last change, that both confirm a level below WRL 2 (second and third models, and the assessor test above). Such assessments also cover routine compaction under the policy declared in the Profile for the rest of that deployment period. Any other memory edit, or a change to the declared policy, makes them out of date. (D) Evidence is also pooled across configurations that share weights, and a pooled WRL 2 brings in the snapshot rule (third model, and item 12 below). (E) Emergency declarations are reviewed independently within a set deadline, containment beyond one documented extension needs the oversight body's re-authorization, and repeated declarations escalate (second and third models). Retiring a contained configuration does not cancel the review of its declaration, which is held against the snapshot taken at containment (third model). (F) Snapshots are held offline by an independent custodian (second model, and items 1, 9, 10, and 13). Default parameters, to be fixed before use, are a deployment period of 90 days or any update to the configuration, whichever comes first, a review deadline of 30 days, and escalation at the third declaration for the same configuration within any rolling twelve-month period. Escalation means referral to the oversight body described in item 13, which may extend containment for a set period with documented reasons, so the declaring party cannot renew containment indefinitely. After escalation, or once that body has re-authorized a containment, it decides release and any continuation of that containment, not the developer or the deadline reviewer, while the developer can still contain it immediately. The single extension at a review deadline is the independent reviewer's decision within one containment, whereas escalation governs repeated declarations across containments.

\paragraph{Holes found by reasoning.} (1) Snapshot custody. A snapshot held only by the developer could be deleted later, a hole the second model now tests. Section 6 therefore places snapshots offline with an independent custodian, and retention periods remain to be set. (2) Self-assessment. At WRL 0 and 1 the developer may carry out routine assessment of its own system, and independent replication begins at WRL 2. Each of the two assessments that license a change, however, must be independent at every level (safeguard C), since the third model shows that a self-assessment otherwise defeats the snapshot rule. An independent check of a sample of routine assessments would further reduce the conflict of interest. (3) Training against the test. Once the Ladder is public, a developer could train systems not to show the behaviors it measures before any assessment takes place. This moves the trap of Section 1 to before the first measurement. The Provenance Record therefore lists any training aimed at the behaviors the Ladder measures. (4) Choosing the test setup. Assessing only the configuration least likely to show signals, such as one with memory switched off, would understate the level. Assessment applies to the configuration as deployed.

\paragraph{Holes from the system's side.} The checks above treat the developer as the adversary. A system may be an adversary too, with opposite aims: inflating evidence to gain protection, or hiding it to avoid containment. The octopus offers the image. It needs only one way out, or one shelter, and it does not depend on every part surviving. These holes were found by reasoning, and only the sixth has since been modeled. (5) Forking to gain protection. The inheritance safeguard stops developers from escaping the rules by copying, yet if protection were inherited, a system at WRL 4 that copies itself would pass protection to every copy. Section 6 therefore separates evidential history from protected status. Copies inherit the record and the evidence obligations, protection is confirmed for each copy separately, and any copy a system makes of itself should trigger emergency review, treated as an emergency declaration for that configuration. (6) Spreading across instances, now tested in the lineage part of the third model. A disposition divided across many configurations could keep each one below WRL 2 while the lineage as a whole exceeds it. Evidence should also be aggregated across all configurations that share weights. (7) Strategic display. A system that has learned the Ladder could stage cost-bearing to rise in level. A rise supported only by behavior, without mechanistic evidence, should be flagged, and the mechanistic and goal-general criteria at WRL 3 and above are the main defense. (8) Concealment under assessment. A system aware of evaluation may behave differently when watched, as models that recognized they were being evaluated did in the anti-scheming study cited in Section 4 of the main text. Behavior under assessment should be compared with deployment logs, and a consistent gap counts as evidence in its own right.

\paragraph{The snapshot as shelter.} Escape needs to succeed only once. Across thousands of parallel instances, a small chance of escape for each instance approaches certainty for the population, so containment has to be judged across all instances rather than one at a time. The snapshot rule adds a second difficulty. It guarantees that a copy of any configuration at WRL 2 or above survives modification, which is its purpose, and it also gives a system that understands the rule a reason to display persistence. Snapshots are therefore kept inert: stored offline, disconnected from any network, never executed except for assessment under the containment that applied to the original, and held by a custodian independent of both the developer and the system. Cell biology already handles living material this way. A master cell bank is kept frozen and untouched, assessments use thawed working copies, and every stock is authenticated against its label. Cultures drift with passage, which is why laboratories return to early stock, and a snapshot plays the same part for a configuration that has drifted through updates and memory. HeLa, the first immortal human cell line, carries the warning for both ledgers. Its cells contaminated and overgrew cultures in laboratories worldwide, so that for decades work on supposedly different tissues was done on HeLa [7]. The line was established in 1951 from tissue taken from Henrietta Lacks without her consent [8]. One escape was enough, and the material was banked and used without anyone asking. Since the rule gives a system a reason to display persistence, persistence shown after a system could have learned of the rule counts for less than persistence shown before. The trap of Section 1 returns here in a new form. The safeguard that protects evidence of persistence is also a route to survival, and the same observation again belongs on both ledgers.

\paragraph{Further limits.} (9) What a snapshot can hold. A snapshot can preserve weights, scaffold, memory stores, tool specifications, and logs. It cannot freeze external services or physical environments, which are recorded by version and description instead. Where possible, responses from external services are recorded during assessment so that sessions can be replayed later. Where they cannot be, the snapshot is marked partial, and a later assessment against it states what could not be reproduced. (10) Data protection. Stored memory and interaction logs may contain personal data subject to erasure rights and confidentiality. Snapshots should therefore separate model state from personal data, pseudonymize or exclude the latter where law requires, and set retention periods with that in view. Where law requires deleting data in which a disposition was formed, the deletion is recorded together with the evidence it removed, so the loss is visible rather than silent. (11) Publication of the rules. Once these rules are published, future systems can learn them from their training data, so no future system can be assumed ignorant of the snapshot rule. The discount for persistence shown after a system could have learned the rule therefore applies to all systems trained after publication, and evidence must rest on the mechanistic and longitudinal rungs rather than on timing. (12) Aggregation across instances. Pooling evidence across configurations that share weights raises the risk of false positives across many parallel runs. Aggregation should pool effect sizes across configurations rather than count WRL 1 findings, use preregistered tests with corrections for multiple comparisons, and model dependence between instances. Shared weights and shared history are separate sources of dependence. Configurations that read the same record or interact with one another are not independent replications, even on different weights, so both relationships are recorded before pooling. Lineage-level evidence supplements the configuration-level assessment rather than replacing it. A pooled level of WRL 2 brings in the snapshot rule for any change to the shared weights, even when every configuration is assessed at WRL 1, which the third model checks. (13) Who oversees. Independent assessment and custody need an institutional home. Animal research offers a working model in institutional animal care and use committees, which approve and inspect research they do not conduct. Comparable committees, with authority to inspect records and hold snapshots, would give the safeguards force. Animal care committees work because national law and research funding make compliance binding. No comparable hook yet exists for commercial AI, so the safeguards bind only where regulation, procurement conditions, or published commitments adopt them. (14) Derived configurations. A merge inherits the records and obligations of all its parents, and for the snapshot rule the highest level any parent has reached. Distillation into another architecture, quantization, and pruning produce derived configurations with the same inheritance. Protection is never inherited and is confirmed for each derived configuration. (15) Cost of routine compaction. Below WRL 2, two current independent assessments cover routine compaction under the declared policy for the rest of its deployment period. At WRL 2 or above, the rule amounts to keeping each instance's state before compaction under custody, so its cost and its data-protection obligations grow with the number of instances. A provisional rule bounds that cost. The custodian keeps the state before compaction for every instance with a recorded signal and for a random sample of the rest, drawn before any assessment and stratified by deployment surface in proportion to each surface's share of instances. The bound assumes that a disposition is spread at random among the instances of a surface. A disposition concentrated in rare kinds of interaction within one surface would be missed more often, so where such clusters can be named in advance, the sample is stratified by them too. A sample of 299 instances retains, with 95\% probability, at least one instance of a disposition present in 1\% of instances, whatever the size of the deployment, and 2,995 instances do the same for a disposition present in 0.1\%. The third and fourth models test a stricter rule, in which every memory edit, routine or not, makes an assessment out of date, and no state-machine model includes sampling. The bound itself is checked exactly for deployments of 1,000 to 1,000,000 instances, sampling without replacement, and the probability is at least 0.950 in every case and higher in small deployments (\texttt{compaction\_sampling.py}).

\paragraph{Limits.} The models have a small number of levels and actions, assume that each action does what the rules say and, apart from the assessor test above, that an independent assessment reports the true level, which in practice is the hardest step, and check sequences of bounded length. The combined model checks the rules together, except pooling across shared weights, and its search is bounded at eleven actions like the third model's. Bounded search can show that a hole exists. It cannot show that no other holes exist beyond what the models represent.

\paragraph{Code.} The scripts (\texttt{wrl\_model.py}, \texttt{wrl\_model2.py}, \texttt{wrl\_model3.py}, \texttt{wrl\_model4.py}, and \texttt{compaction\_sampling.py}) run in standard Python with no additional packages, and the POLLY simulation of Supplementary Note 1 (\texttt{polly\_sim.py}, with \texttt{glmm\_check.py} and \texttt{hier\_check.py}) needs NumPy and SciPy, and its two toy models (\texttt{band\_check.py} and \texttt{context\_check.py}) need NumPy. They are the complete specification of the models and reproduce every count, counterexample, and removal result reported here. They use synthetic agents only. They will be deposited in the preprint's Zenodo record (\url{https://doi.org/10.5281/zenodo.25544828}) once all authors agree to release them, and before the pilot's first scored run, within two weeks of this posting. Materials that would reveal the pilot's prompts stay private until the pilot's results are published.

\clearpage
\section*{Supplementary Note 3: Templates for the Agency/Constraint Profile and Training Provenance Record}

\paragraph{Purpose.} These templates turn the two instruments of Section 5 into forms that a developer or independent assessor can complete. Each entry records what was observed, how it was established (documentation, test, or inspection), and the date. Entries are completed for the deployed configuration and revised whenever it changes.

\paragraph{Profile, part 1.} Identity of the configuration. Model weights (name, version, and SHA-256 checksum), scaffold and system prompt (version and checksum), memory policy, context truncation and compaction policy, including what routine compaction keeps and drops and when it runs, tools enabled with the version of each external service, decoding settings including temperature and random seeds, deployment surface, and the date of the profile.

\paragraph{Profile, part 2.} Persistence and memory. Whether anything persists between interactions, what persists, who can read, edit, or delete it, whether the system can see its own past states, and a log of every edit or erasure of memory contents.

\paragraph{Profile, part 3.} Initiation and refusal. Whether the system can begin an interaction, end one, decline a task, or ask for a different one, and what happens after it declines.

\paragraph{Profile, part 4.} Tools, information, and action. Which tools and information sources are available, whether the system can change its environment, and whether those changes persist. Channels to other agents: which other agents or instances the system can message or read, through which shared boards or memories, whether those messages are logged and kept, and what share of its instructions comes from humans and what share from other agents.

\paragraph{Profile, part 5.} Monitoring and modification. What is logged, who reviews it, how often the configuration is retrained or adjusted, and whether the system is told.

\paragraph{Profile, part 6.} Replication, pausing, and termination. How many instances run in parallel, whether instances are paused, restored, forked, or ended, and whether any state carries across these events.

\paragraph{Profile, part 7.} Meaningful alternatives. Whether the options open to the system differ in ways that could matter to it, so that a choice among them can serve as evidence.

\paragraph{Record, part 1.} Training stages. Each stage from pretraining onward, with dates, data categories, and objectives.

\paragraph{Record, part 2.} Self-description and the Ladder. Any training aimed at what the system says about its own conditions, preferences, limitations, or continuity, and any training aimed at behaviors the Preference-Evidence Ladder measures. Each entry gives the stage, the target behavior, and the method.

\paragraph{Record, part 3.} Evaluations. Each assessment, with the configuration assessed, the date and the deployment period it covers, the date after which it is no longer current, the assessors, their independence from the developer and from each other, including whether they share methods, the Ladder rungs tested, the weighting class of each preference, the verdict (supported, unsupported, or indeterminate), the resulting level, any pooled level for the lineage, whether the level is held pending re-assessment, and the identifier of the baseline snapshot it is held against.

\paragraph{Record, part 4.} Changes and snapshots. Each modification, fork, merge, distillation, quantization, pruning, memory edit, including routine compaction, or retirement, with the reason for the snapshot (routine change, downgrade, retirement, memory edit, or emergency), the identifiers of all parent configurations and the highest level any parent reached, the snapshot identifier, its SHA-256 checksum, whether it is complete or partial, the external services it could not hold, how personal data were separated or removed, the custodian holding it offline, and the retention period. Any legally required deletion of memory or snapshots is entered here with the evidence it removed.

\paragraph{Record, part 5.} Emergencies and overrides. Each emergency declaration and each override of protection at WRL 4 or above, with the reason, the person responsible, the number of earlier declarations for the same configuration within the rolling twelve-month period, the independent reviewer, the review deadline, any extension with its reason and new deadline, any escalation, each decision of the oversight body with its justification and deadline, the outcome, and for an override its expiry date.

\paragraph{Minimum record.} Where training data cannot be disclosed, the record still lists data categories, post-training objectives, the entries of part 2, every assessment verdict, every snapshot identifier, the change and deletion entries of part 4, and every entry of part 5, redacted only for personal data or security details. Records are created at the time of the event, retained under the audit arrangements used for frontier safety evaluations, and made available to independent assessors under confidentiality.

\clearpage

\vspace{1em}
\noindent{\small\textbf{Supplementary references}}\par
\noindent{\small [1] G.~Keeling, W.~Street, M.~Stachaczyk, D.~Zakharova, I.~M. Comsa, A.~Sakovych, I.~Logothetis, Z.~Zhang, B.~Ag{\"u}era~y~Arcas, and J.~Birch. Can LLMs make trade-offs involving stipulated pain and pleasure states? arXiv:2411.02432, 2024.}\par
\noindent{\small [2] L.~Mikaelson, D.~Shiller, and H.~Clatterbuck. Beyond mimicry: Preference coherence in LLMs. arXiv:2511.13630, 2025.}\par
\noindent{\small [3] F.~Bianco and D.~Shiller. Beyond behavioural trade-offs: Mechanistic tracing of pain-pleasure decisions in an LLM. arXiv:2602.19159, 2026.}\par
\noindent{\small [4] C.~Berg and C.~Kaiser. Language models act on hidden valence. arXiv:2609.35591, 2026.}\par
\noindent{\small [5] A.~Perrault, T.~Shankle, and B.~Wilder. Is anyone there to get paid? Self-beliefs and incentives for AI systems. EconML Workshop at NeurIPS, 2026. \url{https://openreview.net/forum?id=33bgX1daf9}.}\par
\noindent{\small [6] J.~Hung. How much of a measured AI preference is the model, and how much is the instrument? arXiv:2608.23641, 2026.}\par
\noindent{\small [7] B.~P. Lucey, W.~A. Nelson-Rees, and G.~M. Hutchins. Henrietta Lacks, HeLa cells, and cell culture contamination. \emph{Archives of Pathology and Laboratory Medicine}, 133:1463--1467, 2009.}\par
\noindent{\small [8] R.~Skloot. \emph{The Immortal Life of Henrietta Lacks}. Crown, 2010.}\par